\documentclass[letterpaper,twocolumn,10pt]{article}
\usepackage{usenix-2020-09}

\usepackage{tikz}
\usetikzlibrary{shapes.geometric, arrows.meta, positioning, fit, calc, shadows.blur, decorations.pathreplacing}
\usepackage{fontawesome5}
\usepackage{subcaption}

\usepackage{graphicx}
\usepackage{multirow}
\usepackage[ruled,linesnumbered]{algorithm2e}
\usepackage{amsmath}
\usepackage{booktabs}
\usepackage{array}
\usepackage{dblfloatfix}
\usepackage[table]{xcolor}
\usepackage[inline]{enumitem}
\usepackage{pifont}
\usepackage{tabularx}
\usepackage{makecell}

\newcolumntype{Y}{>{\centering\arraybackslash}X}
\newcommand{\cmark}{\ding{51}}
\newcommand{\xmark}{\ding{55}}

\newif\ifanonymized
\anonymizedfalse

\newcommand{\publicmsbenchname}{EdgeEnergyBench}
\newcommand{\publiceperfname}{EEProfiler}
\newcommand{\publicccaname}{EE-CCA}

\ifanonymized
  \DeclareRobustCommand{\msbench}{\textit{SystemA}}
  \DeclareRobustCommand{\eperf}{ToolA}
  \DeclareRobustCommand{\cca}{MethodA}
  \newcommand{\papertitle}{Anonymous Technical Report on Explainable Energy Benchmarking for On-Device AI}
  \newcommand{\paperpdfauthor}{Anonymous Submission}
\else
  \DeclareRobustCommand{\msbench}{\textit{\publicmsbenchname}}
  \DeclareRobustCommand{\eperf}{\publiceperfname}
  \DeclareRobustCommand{\cca}{\publicccaname}
  \newcommand{\papertitle}{\publicmsbenchname\ Technical Report: Power-Trace Alignment and Energy-Efficiency Analysis for Heterogeneous Mobile SoCs}
  \newcommand{\paperpdfauthor}{Huan Yang, Yudong Zhao, Kangqi Wei, Yu Mao, Deyu Zhang}
\fi

\newcommand{\huan}[1]{}
\newcommand{\weikangqi}[1]{}
\newcommand{\deyu}[1]{}

\date{}

\title{\Large \bf \papertitle}
\hypersetup{
  pdftitle={\papertitle},
  pdfauthor={\paperpdfauthor}
}

\ifanonymized
\author{
Anonymous Submission
}
\else
\author{
{\rm Huan Yang}\\
Central South University\\
\texttt{yanghuan9812@csu.edu.cn}
\and
{\rm Yudong Zhao}\\
\mbox{}\\
\texttt{eezyd1992@hotmail.com}
\and
{\rm Kangqi Wei}\\
Central South University\\
\texttt{234712214@csu.edu.cn}
\and
{\rm Yu Mao}\\
Central South University\\
\texttt{8208221511@csu.edu.cn}
\and
{\rm Deyu Zhang*}\\
Central South University\\
\texttt{zdy876@csu.edu.cn} \\
Corresponding author
}
\fi

\begin{document}

\maketitle

\begin{abstract}
On-device AI is increasingly deployed on battery- and thermal-constrained mobile systems, making energy efficiency a first-order concern. Existing benchmarks report latency, throughput, or aggregate energy, but they offer limited support for explaining why one framework--backend--device deployment consumes less energy than another. We present \textbf{\msbench}, an explainable energy benchmark for on-device AI, together with \eperf, a measurement tool for external power--system trace alignment and accelerator-side Performance Monitoring Counter (PMC)/kernel collection on heterogeneous mobile SoCs. This benchmark-plus-tool combination standardizes deployment-level comparison across representative vision, audio, and LLM workloads while providing the low-level evidence needed for diagnosis. Across three mobile/edge platforms and mainstream inference frameworks, we show that deployment energy cost is highly configuration-specific: mature accelerator paths can offer large reductions, but backend maturity, kernel coverage, quantization choices, and DVFS policy strongly shape the final operating point. The synchronized traces then serve as demonstrations of explainability, exposing stage-dependent LLM quantization and DVFS behavior as well as kernel hotspots that can guide compiler and runtime optimization.
\end{abstract}

\begin{sloppypar}
\section{Introduction}

On-device artificial intelligence (AI) has evolved into a foundational capability of modern mobile systems. Today, mobile devices execute a broad range of local AI workloads, including vision and audio processing, and increasingly, on-device large language models (LLMs)~\cite{radford2023robust,radford2021learning,grattafiori2024llama,qwen3}. While this paradigm shift enhances user privacy and response latency, it also elevates energy efficiency to a first-class system design constraint under stringent battery and thermal limitations.

A core challenge lies in the highly deployment-dependent nature of on-device AI energy behavior: an identical model may exhibit drastically different throughput-energy trade-offs across frameworks, backends, hardware platforms, quantization schemes, and runtime policies~\cite{ignatov2018ai,reddi2022mlperf,tu2025aienergy}. Heterogeneous mobile SoCs further exacerbates this complexity: CPUs, GPUs, and NPUs expose different strengths, bottlenecks, and observability interfaces. Consequently, aggregate end-to-end metrics alone are often insufficient to diagnose why one deployment consumes less energy than another.

Existing benchmarks primarily quantify \emph{how fast} a workload runs or \emph{how much} energy it consumes~\cite{ignatov2018ai,reddi2022mlperf,tschand2025mlperf,tu2025aienergy}, yet offer limited visibility into \emph{where and why} energy is spent. For deployment-level AI inference, the relevant power signal is full-system power rather than an isolated accelerator-only figure, because the realized energy cost includes all components that remain active during execution~\cite{tschand2025mlperf}. Explaining deployment-level energy behavior therefore requires correlating external whole-device power measurements with temporally aligned CPU/GPU/NPU execution evidence. Prior mobile/edge studies such as PlatformX~\cite{tu2025platformx} synchronize device and power-monitor timelines mainly through inference start/stop events and then integrate power samples over that coarse execution window, which is suitable for per-inference accounting but too coarse for stage- or kernel-level diagnosis. Without high-rate synchronized instrumentation and a unified benchmark specification, deployment-specific energy results remain difficult to interpret and nearly impossible to optimize systematically.

To address this gap, we present \msbench{}, an explainable energy benchmark tailored for on-device AI, paired with \eperf{}, a measurement tool that addresses two key problems in explainable mobile AI benchmarking: external power--system trace alignment and accelerator-side Performance Monitoring Counter (PMC)/kernel collection on heterogeneous mobile SoCs. The central contribution of the paper is the tight integration of benchmark and measurement: \msbench{} standardizes deployment-level comparison through explicit task definitions, quality targets, reporting metrics, and run rules across representative vision, audio, and LLM workloads, while \eperf{} combines external power--system trace alignment with synchronized CPU/GPU/NPU PMC and framework-level kernel tracing on a shared system timeline, enabling evidence-based energy-inefficiency diagnosis. Using this integrated framework, we demonstrate how explainable benchmarking uncovers critical deployment-specific insights, including framework-evolution effects and stage-dependent LLM quantization and DVFS behavior.

This paper presents three contributions:

\textbf{(1) Explainable benchmark specification.}
We define \msbench{} as a deployment-level benchmark that standardizes task quality targets, comparison units, reporting metrics, and run rules across representative mobile AI workloads. This transforms ad-hoc performance/energy evaluations into rigorous, reproducible benchmarking experiments.

\textbf{(2) \eperf{} tool.}
We develop \eperf{}, a measurement tool that addresses the two key obstacles identified above: external power--system trace alignment and accelerator-side PMC/kernel collection across CPUs and AI accelerators. This enables temporally aligned, micro-architecturally interpretable energy analysis for mobile/edge platforms, and the implementation will be released as open source upon publication.

\textbf{(3) Empirical findings and optimization insights.}
Leveraging the combined benchmark and tracing tool, we identify and characterize representative deployment inefficiencies---including framework evolution impacts, stage-wise LLM quantization trade-offs, and DVFS sensitivity. We further show how synchronized execution--power evidence directly informs practical optimizations for AI frameworks and runtimes.

\section{Motivation and Benchmark Design Requirements}
\label{sec:background_motivation}

\subsection{PMC Foundations for Energy Analysis}
\label{sec:pmc_background}

Conventional metrics (latency, throughput, total energy) quantify how fast a mobile AI workload runs and how much energy it consumes---but not \emph{where and why} energy is spent. This causal view is critical on heterogeneous SoCs, as identical total power can correspond to vastly different efficiencies across CPUs, GPUs, and NPUs.

Energy inefficiency depends not only on power draw, but on useful work per unit energy. Stalls, data dependencies, or inefficient data movement keep hardware active without advancing the workload, effectively wasting power. Addressing this gap requires micro-architectural evidence, not just end-to-end metrics.

PMCs provide exactly this evidence. PMCs are hardware-native, low-overhead registers embedded in CPUs and AI accelerators, continuously recording events such as cache misses, memory transactions, stall cycles, arithmetic-unit activity, fused multiply-add activity, and other pipeline behaviors during execution~\cite{arm_ddi0487,arm_mali_g610}. These signals reveal whether the hardware is spending energy on useful computation or on stalled, under-utilized, or data-movement-dominated execution.

For example, on the CPU side, high cache misses, elevated stalls, and low Instructions Per Cycle (IPC) indicate energy waste while waiting for data, rather than advancing inference. On the accelerator side, a pattern of high memory transactions but low arithmetic logic unit (ALU) or fused multiply-add (FMA) utilization suggests that the workload is dominated by data movement instead of arithmetic throughput, again wasting energy. By exposing such event patterns, PMCs shift the analysis from macroscopic black-box reporting to an evidence-based diagnosis across CPUs and AI accelerators, pinpointing whether the dominant bottleneck arises from memory-access inefficiency, redundant data movement, or compute-pipeline pressure.

\subsection{Limits of Existing Mobile AI Benchmarks}
\label{sec:approaches_limitations}

Existing benchmark suites and applications~\cite{che2009rodinia,stratton2012parboil,ignatov2018ai,reddi2022mlperf,geekbench6,antutu,stressng,weicker1984dhrystone} mainly optimize for performance (e.g., latency and throughput), while recent efforts such as MLPerf Power~\cite{tschand2025mlperf} and AIEnergy~\cite{tu2025aienergy} add energy reporting. However, they still do not provide an integrated way to diagnose \emph{where and why} energy is spent in on-device AI workloads.

Table~\ref{tab:benchmark_explainability_compare} distinguishes aggregate reporting from explainability support. The performance and energy columns indicate whether a suite reports standard end-to-end metrics, whereas the deployment-unit and diagnostic-evidence columns capture whether the benchmark defines task-qualified comparison units and requires evidence that can explain energy differences. Existing suites can therefore report \emph{how much} energy a run consumes, but they offer limited support for identifying which stage, backend, or microarchitectural behavior causes the inefficiency.

\begin{table}[t]
\centering
\caption{Benchmark-level comparison of existing mobile AI benchmarks and \msbench{}. \cmark: supported; \xmark: not supported.}
\label{tab:benchmark_explainability_compare}
\footnotesize
\setlength{\tabcolsep}{2pt}
\renewcommand{\arraystretch}{1.08}
\begin{tabular}{@{}>{\raggedright\arraybackslash}m{0.31\columnwidth}
                >{\centering\arraybackslash}m{0.08\columnwidth}
                >{\centering\arraybackslash}m{0.10\columnwidth}
                >{\centering\arraybackslash}m{0.17\columnwidth}
                >{\centering\arraybackslash}m{0.20\columnwidth}@{}}
\toprule
\makecell[l]{\textbf{Benchmark}} &
\makecell[c]{\textbf{Perf.}} &
\makecell[c]{\textbf{Energy}} &
\makecell[c]{\textbf{Deploy.}\\\textbf{Unit}} &
\makecell[c]{\textbf{Diag.}\\\textbf{Evidence}} \\
\midrule
\makecell[l]{Rodinia / Parboil\\\cite{che2009rodinia,stratton2012parboil}} & \cmark & \xmark & \xmark & \xmark \\
\makecell[l]{AI Benchmark /\\Geekbench / AnTuTu\\\cite{ignatov2018ai,geekbench6,antutu}} & \cmark & \xmark & \xmark & \xmark \\
\makecell[l]{MLPerf Inference~\cite{reddi2022mlperf}} & \cmark & \xmark & \cmark & \xmark \\
\makecell[l]{MLPerf Power~\cite{tschand2025mlperf}} & \cmark & \cmark & \cmark & \xmark \\
\makecell[l]{AIEnergy~\cite{tu2025aienergy}} & \cmark & \cmark & \cmark & \xmark \\
\makecell[l]{\textbf{\msbench}} & \cmark & \cmark & \cmark & \cmark \\
\bottomrule
\end{tabular}
\vspace{2pt}
{\footnotesize \parbox{\columnwidth}{\textit{Abbrev.:} Perf. = end-to-end performance benchmarking (e.g., latency, throughput, or score); Deploy. Unit = the benchmark defines task-qualified deployments as its comparison unit; Diag. Evidence = benchmark results are defined to include synchronized explanatory evidence for diagnosis. For \msbench{}, this benchmark-output requirement is realized by the supporting \eperf{} tool in Section~\ref{sec:framework}.}}
\end{table}

These gaps motivate two benchmark-level requirements for explainable on-device AI benchmarking:

\textbf{Requirement 1: Task-Qualified, Deployment-Level Comparison.}
The benchmark must compare \emph{deployments}, not isolated models or hardware targets. Each comparison unit should correspond to a concrete tuple of task, device, framework/backend, and runtime configuration, and it should enter the benchmark only after satisfying a minimally usable task-quality threshold. This keeps heterogeneous CPU/GPU/NPU results task-grounded and comparable under a single benchmark definition.

\textbf{Requirement 2: Explainability-Ready Benchmark Outputs.}
The benchmark should not stop at reporting throughput and energy; it needs explanatory evidence that attributes deployment-level results to execution stages and heterogeneous compute backends. In practice, this means the benchmark outputs should be analyzable together with synchronized external power, PMC, and execution records across CPU/GPU/NPU execution paths. Existing runtime-integrated profilers and engine-specific tracing support, such as those used in MNN~\cite{alibaba2020mnn}, TFLite~\cite{tensorflow2015-whitepaper}, ProfInfer~\cite{zou2026profinfer}, and nnPerf~\cite{chu2023nnperf}, can expose execution timing or kernel-local traces within a given software stack, but they do not by themselves provide a shared timeline that jointly aligns whole-device power, cross-subsystem PMCs, and execution records across heterogeneous backends. External power--system trace alignment and accelerator-side PMC/execution-trace collection are therefore the supporting measurement capabilities needed to realize this requirement in practice.

Section~\ref{sec:overview} translates these two requirements into the task, deployment, reporting, and run rules of \msbench{}, and Section~\ref{sec:framework} presents \eperf{} as the supporting measurement tool that realizes the explainability-ready evidence requirement.


\section{\msbench{} Specification}
\label{sec:overview}

Section~\ref{sec:background_motivation} motivates \msbench{}; here we define its scope, comparison units, metrics, and run rules. Later figures and analyses are therefore instances of one benchmark specification, while Section~\ref{sec:framework} presents \eperf{} as the supporting measurement tool.

\subsection{Scope of \msbench}

\msbench{} targets \emph{on-device inference} on battery- and thermal-constrained mobile systems. It covers representative vision, audio, and mobile-LLM deployments on CPU, GPU, and NPU paths when available. Its primary outputs are deployment-level task quality, throughput, and energy cost, with synchronized PMC--power traces as explanatory evidence.

\subsection{Tasks, Deployments, and Metrics}

\textbf{Benchmark tasks.} A benchmark task is a user-facing inference problem defined by {\emph{scenario, model, qualification dataset, qualification threshold}}. It specifies both the problem to solve and the minimum quality bar before any energy-cost comparison proceeds. This is decoupled from the performance--energy workload profile, which fixes only the runtime input shape or sequence length for repeatable measurement. Table~\ref{tab:benchmark_models} summarizes the tasks and thresholds.

\begin{table}[t]
  \centering
  \caption{Benchmark tasks and qualification thresholds}
  \label{tab:benchmark_models}
  \small
  \renewcommand{\arraystretch}{1.2}
  \setlength{\tabcolsep}{4pt}
  \begin{tabularx}{\columnwidth}{
    >{\raggedright\arraybackslash}p{0.25\columnwidth}
    >{\raggedright\arraybackslash}p{0.20\columnwidth}
    >{\raggedright\arraybackslash}p{0.18\columnwidth}
    >{\raggedright\arraybackslash}X
  }
    \toprule
    \textbf{Scenario} & \textbf{Model} & \textbf{Data Set} & \textbf{Qualification Threshold} \\
    \midrule
    Classification & MobileNetV2 & ImageNet & Top-1 $\geq$ 0.71 \\
    Classification & ResNet-50 v1.5 & ImageNet & Top-1 $\geq$ 0.80 \\
    Classification & MobileViT-S & ImageNet & Top-1 $\geq$ 0.76 \\
    \midrule
    ASR & Whisper-Tiny & LibriSpeech & WER (\%) $\leq$ 11.0 \\
    Zero-shot classification & CLIP ViT-B/32 & ImageNet & Top-1 $\geq$ 0.58 \\
    \midrule
    Multiple-choice QA & Llama3.2-1B & MMLU Lite & Accuracy $\geq$ 0.24 \\
    Multiple-choice QA & Qwen3-1.7B & MMLU Lite & Accuracy $\geq$ 0.24 \\
    \bottomrule
  \end{tabularx}
\end{table}

Task qualification uses ImageNet Top-1 for the vision tasks, LibriSpeech test-clean WER for Whisper-Tiny, and MMLU Lite (5-shot) accuracy for Llama3.2-1B and Qwen3-1.7B~\cite{panayotov2015librispeech,russakovsky2015imagenet,hendrycks2020measuring}. The thresholds in Table~\ref{tab:benchmark_models} serve as admission criteria for the main benchmark rather than as a model-quality ranking. Following MLPerf Inference and AIEnergy~\cite{reddi2022mlperf,tu2025aienergy}, \msbench{} separates task qualification from performance--energy measurement: only task-qualified deployments appear in the main figures, while sub-threshold variants are reported separately. Representative floating-point qualification results are provided in Appendix~\ref{app:backend_qualification}, and supplementary CPU-side quantized LLM accuracy results in Appendix~\ref{app:quantized_llm_accuracy}.

\textbf{Deployments.} A deployment is \emph{task + target device + framework/backend + precision/runtime configuration}. The runtime configuration includes the execution substrate (CPU, OpenCL/Vulkan GPU, or QNN NPU), the model precision or quantization scheme, and other backend settings that materially affect execution. \msbench{} compares only task-qualified deployments under the same benchmark rules.

\textbf{Reports.} \msbench{} reports task quality together with deployment-level performance and energy cost. Vision and audio use FPS or samples/s and mJ/inference. LLMs report prefill tokens/s, decode tokens/s, prefill mJ/token, and decode mJ/token separately; we do not aggregate prefill and decode because the two stages differ substantially in execution behavior. Unless noted otherwise, values are arithmetic means after warm-up.

\subsection{Run Rules}

After qualification, all deployments of the same task use a fixed workload profile: 224$\times$224 inputs for MobileNetV2, ResNet-50 v1.5, and CLIP ViT-B/32; 256$\times$256 for MobileViT-S; 30-second preprocessed audio clips for Whisper-Tiny; and a 1024-token prompt plus 128 generated tokens for LLMs, with prefill and decode measured separately.

The measurement protocol is likewise fixed across devices. All experiments use a BlueBird BLU 939 external power monitor~\cite{bluebird_blu939} at 100\,kHz, with supply voltage set to 4.2\,V for OnePlus 13T and Pixel 7 Pro and 4.8\,V for Orange Pi 5 Plus. Unless otherwise stated, MobileNetV2, ResNet-50 v1.5, and MobileViT-S use 10 warm-up and 100 measured runs, while CLIP ViT-B/32, Whisper-Tiny, and all LLM tasks use 3 warm-up and 30 measured runs. Warm-up runs are excluded, and measured runs use a 10-second cooldown plus an external fan to limit thermal drift.

\section{\eperf{} Measurement Tool}
\label{sec:framework}

\begin{figure}[!t]
\centering
\includegraphics[width=\linewidth]{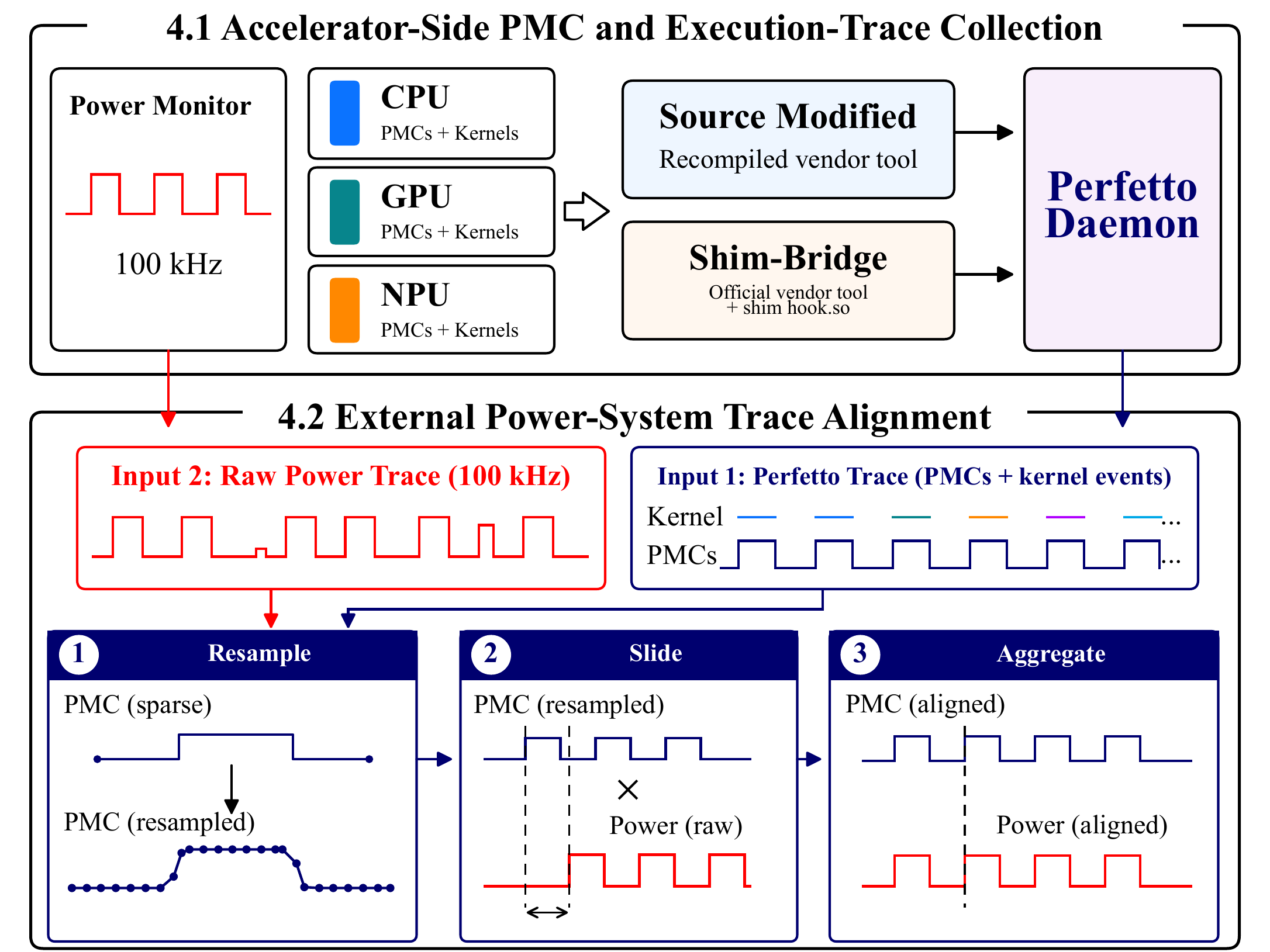}
\caption{System overview of \eperf{}. Profiler integration unifies PMCs and execution records in Perfetto, and \cca{} aligns the external 100~kHz power stream to the same timeline.}
\label{fig:eperf_overview}
\end{figure}

To realize the explainability-ready outputs required by \msbench{}, we design \eperf{}, a supporting measurement tool rather than the benchmark itself. Here, \emph{execution records} denote timestamped intervals of framework-level operators or device-level compute kernels on CPUs or AI accelerators, rather than OS-kernel events. As summarized in Figure~\ref{fig:eperf_overview}, \eperf{} provides two coupled capabilities: collecting accelerator-side PMC/execution records on the shared Perfetto \texttt{CLOCK\_MONOTONIC}\footnote{\texttt{CLOCK\_MONOTONIC} is a monotonically increasing system clock that measures elapsed time since boot and is not affected by wall-clock adjustments.} timeline and aligning the external power stream to that same system-trace timeline. Together they produce the synchronized evidence needed for deployment-level diagnosis.

\subsection{Accelerator-Side PMC and Execution-Trace Collection}
\label{sec:cross_subsystem_tracing_framework}

\begin{table}[htbp]
\centering
\caption{Perfetto integration modes of CPU/GPU/NPU profiling tools.}
\label{tab:pmc_tools_vendor_summary}
\footnotesize
\setlength{\tabcolsep}{3pt}
\begin{tabularx}{\columnwidth}{@{}>{\raggedright\arraybackslash}p{0.24\columnwidth} >{\raggedright\arraybackslash}X >{\raggedright\arraybackslash}p{0.23\columnwidth}@{}}
\toprule
\textbf{Hardware Target} & \textbf{Profiling Tool / Driver} & \textbf{Integration Mode}  \\
\midrule
Mali GPU             & libGPUCounters~\cite{libgpucounters}           & Source-modified  \\ 
\midrule
ARM CPU              & Perf / Simpleperf~\cite{simpleperf}       & Shim-bridged
 \\
\midrule
Adreno GPU           & Snapdragon Profiler~\cite{snapdragon_profiler}     & Shim-bridged  \\
\midrule
    Hexagon NPU  & Hexagon Profiler~\cite{hexagon_profiler}        & Shim-bridged  \\

\bottomrule
\end{tabularx}
\end{table}

To perform end-to-end bottleneck analysis for on-device AI, it is essential to collect PMC and execution traces from AI accelerators together with CPU execution in a unified tracing framework with a globally synchronized timeline. This subsection corresponds to the profiler-integration path in Figure~\ref{fig:eperf_overview}, where heterogeneous PMC sources and execution records are first normalized into the shared Perfetto timeline. We adopt Perfetto~\cite{perfetto} as the unified tracing backend for two reasons: (1) it natively supports \texttt{CLOCK\_MONOTONIC}, enabling accurate timestamp alignment across CPU, GPU, and NPU traces; (2) it provides a practical unified tracing infrastructure with low-overhead event collection, making it a suitable backend for synchronized multi-accelerator tracing.

\textbf{Perfetto-integrability analysis of existing profiling tools.} As summarized in Table \ref{tab:pmc_tools_vendor_summary}, we classify the profiling tools needed for CPU, GPU, and NPU tracing according to how they can be integrated with Perfetto. Specifically, tools are divided into two categories: Source-modified and Shim-bridged. The source-modified category applies to open-source tools with modifiable source code, which can be co-compiled with the Perfetto framework for direct integration. The Mali GPU with libGPUCounters~\cite{libgpucounters} is the representative example. In contrast, shim-bridged tools cannot be directly integrated via source modification and instead require a lightweight shim layer with runtime function hooking to bridge them into the Perfetto pipeline. This category further includes two sub-types: open-source tools (e.g., ARM CPU's Perf/Simpleperf~\cite{simpleperf}) that are difficult to extend and co-compile with Perfetto, and closed-source vendor tools (e.g., Snapdragon Profiler~\cite{snapdragon_profiler} for Adreno GPU, Hexagon Profiler~\cite{hexagon_profiler} for the Hexagon accelerator) that expose no public integration interface and therefore require binary-level hooking for non-intrusive runtime bridging.

\textbf{Design of the lightweight and non-intrusive shim layer.} To integrate the profiling tools with Perfetto, we design a lightweight, non-intrusive shim layer that preserves the native workflow of the original PMC tool without modification. Instead, the shim layer hooks binary-level internal functions responsible for retrieving PMC values, creates a sideband copy of the returned PMC samples, and attaches global \texttt{CLOCK\_MONOTONIC} timestamps provided by Perfetto to these copies. The timestamped samples are then forwarded to the Perfetto daemon, which serializes them into a unified trace file alongside events from other devices. This three-tier architecture, with the existing PMC tool as the upstream data source, the shim layer as the non-intrusive forwarding bridge, and Perfetto as the unified tracing backend, eliminates the need to rewrite vendor-proprietary tools and significantly reduces integration complexity and maintenance overhead.


\textbf{Integrating CPU/GPU/NPU execution traces into Perfetto.} To analyze performance bottlenecks in framework operators and compute kernels, we integrate execution traces from CPU, GPU, and NPU paths into a unified Perfetto timeline based on \texttt{CLOCK\_MONOTONIC}. For synchronous CPU operators, we directly instrument function entry/exit points (using inline hooks for static or hidden symbols) and record timestamps in host time. For asynchronous GPU dispatch, we hook submission APIs, inject event or query objects, and recover hardware start/end timestamps upon completion. For NPU graph execution, we hook graph entry points, inject profile handles when necessary, and parse per-node timestamps from returned trace buffers. Because GPU and NPU timestamps typically operate in device-specific clock domains, we estimate host--device clock offsets using runtime timer-pair mapping and convert all events to \texttt{CLOCK\_MONOTONIC} before merging. Once these execution slices are on the shared timeline, their energy can be attributed by accumulating the synchronized power samples over each $[t_{start}, t_{end}]$ interval. To minimize tracing overhead, fast-path hooks capture only minimal metadata and enqueue compact trace records, while a background worker performs deferred completion handling, clock conversion, and final writes to the Perfetto producer interface.

As such, this component provides the accelerator-side observability required by Requirement~2 and supplies the unified system trace to which external power can later be aligned.

\subsection{External Power--System Trace Alignment}
\label{sec:temporal_alignment_and_data_fusion}
The goal of this component is to map the external power stream onto the same \texttt{CLOCK\_MONOTONIC} timeline used by the system trace, so that measured power can be jointly analyzed with PMC samples and execution records. As shown by the power--system trace alignment path in Figure~\ref{fig:eperf_overview}, this step complements the profiler-integration path by bringing the 100~kHz external power stream into the same timeline. This is necessary because the two traces differ in both sampling rate and timestamp domain: the power monitor samples at 100~kHz in its local clock, whereas the raw device-side periodic PMC stream used for whole-trace synchronization is typically collected below 1~kHz and recorded in absolute system time. Consequently, the later sub-ms PMC plots use repeated-run kernel-local fitted estimates for the same representative interval, while the power plots are direct slices from the synchronized 100~kHz stream; Appendix~\ref{app:sub_ms_pmc_recovery} details this procedure.

Alignment is performed at the \emph{sample-stream level}, not per individual counter. Each timestamped PMC sample batch is reduced to a workload-sensitive \emph{anchor signal} $X_{raw} = \{(t^{PMC}_i, s_i)\}$ derived from the original PMC batch $C_{raw} = \{(t^{PMC}_i, \mathbf{v}^{PMC}_i)\}$, where $t^{PMC}_i$ is the system timestamp of the $i$-th PMC sample, $s_i$ is the corresponding anchor value used for alignment, and $\mathbf{v}^{PMC}_i$ is the full PMC vector recorded at that timestamp. The raw power trace is written as $Y_{raw} = \{(t^{rel}_j, P_j)\}$. 

Figure~\ref{fig:eperf_overview} summarizes this alignment path as three steps: \emph{Resample}, \emph{Slide}, and \emph{Aggregate}. Algorithm~\ref{alg:cc_align} formalizes the same three-step procedure.


\begin{algorithm}[t]
\SetAlgoLined
\LinesNotNumbered
\small
\KwIn{PMC anchor trace $X_{raw} = \{(t^{PMC}_i, s_i)\}$, original PMC batch $C_{raw}$, raw power trace $Y_{raw}$, and $T_s$.}
\KwOut{$\mathcal{D}_{sync}$ from $C_{raw}$ augmented with $\{E_i, \bar{P}_i\}$, and optimal offset $\tau^*$.}
\tcp{Step 1: Resample the PMC anchor trace to the power timeline}
$t^{PMC}_{start} \leftarrow t^{PMC}_0,\quad t^{PMC}_{end} \leftarrow t^{PMC}_{|X_{raw}|-1}$\;
$\hat{t}^{PMC}_i \leftarrow t^{PMC}_i - t^{PMC}_{start}$ for all samples in $X_{raw}$\;
$\hat{X}_{raw} \leftarrow \{(\hat{t}^{PMC}_i, s_i)\}$\;
$L_x \leftarrow \lfloor (t^{PMC}_{end} - t^{PMC}_{start}) / T_s \rfloor + 1$\;
$x_{interp} \leftarrow \{f_{interp}(\hat{X}_{raw}, n \cdot T_s)\}_{n=0}^{L_x-1}$\;
$\tilde{x} \leftarrow \text{Normalize}(x_{interp} - \text{Mean}(x_{interp}))$\;

\tcp{Step 2: Slide over the raw power stream to recover the optimal temporal offset}
$L_y \leftarrow \text{Length}(Y_{raw}), \quad R_{max} \leftarrow -\infty, \quad \tau^* \leftarrow 0$\;
\For{$\tau = 0$ \KwTo $L_y - L_x$}{
    $y_{\tau} \leftarrow \{Y_{raw}[n + \tau].P\}_{n=0}^{L_x-1}$\;
    $\tilde{y}_{\tau} \leftarrow \text{Normalize}(y_{\tau} - \text{Mean}(y_{\tau}))$\;
    $R_{curr} \leftarrow \sum_{n=0}^{L_x-1} \tilde{x}[n] \cdot \tilde{y}_{\tau}[n]$\;
    \If{$R_{curr} > R_{max}$}{
        $R_{max} \leftarrow R_{curr}, \quad \tau^* \leftarrow \tau$\;
    }
}
$Y_{sync} \leftarrow \text{CalibrateToMonotonic}(Y_{raw}, t^{PMC}_{start}, \tau^*, T_s)$\;

\tcp{Step 3: Aggregate synchronized power over PMC intervals}
\For{each consecutive PMC interval $[t^{PMC}_i, t^{PMC}_{i+1}]$ induced by $C_{raw}$}{
    $E_i \leftarrow \sum_{k \in [t^{PMC}_i, t^{PMC}_{i+1}]} Y_{sync}[k].P \cdot \Delta t_{raw}, \quad \bar{P}_i \leftarrow E_i / (t^{PMC}_{i+1} - t^{PMC}_i)$\;
}
$\mathcal{D}_{sync} \leftarrow \text{Merge}(C_{raw}, \{E_i, \bar{P}_i\})$\;
\Return $\mathcal{D}_{sync}, \tau^*$\;

\caption{Power--Trace Cross-Correlation Alignment (\cca)}
\label{alg:cc_align}
\end{algorithm}

\textbf{Correlation-Driven Trace Alignment Algorithm (\cca).} As summarized by the \emph{Resample--Slide--Aggregate} path in Figure~\ref{fig:eperf_overview} and formalized in Algorithm~\ref{alg:cc_align}, \cca{} proceeds in three stages. In \emph{Resample} (Step~1 in Figure~\ref{fig:eperf_overview} and Algorithm~\ref{alg:cc_align}), \cca{} converts the PMC anchor trace to a relative timeline, resamples only that anchor trace to the power-monitor interval, and demeans/normalizes the interpolated anchor before offset search. In \emph{Slide} (Step~2), \cca{} slides over the raw power stream with demeaned and normalized candidate windows to recover the optimal temporal offset $\tau^*$, then uses this offset to calibrate the original power samples into the device \texttt{CLOCK\_MONOTONIC} domain. In \emph{Aggregate} (Step~3), \cca{} accumulates the synchronized original power samples over each consecutive PMC interval induced by $C_{raw}$ to recover $E_i$ and $\bar{P}_i$, and merges these values back into the full PMC batch $C_{raw}$ rather than into the anchor alone. Together, these three stages handle both sampling-rate mismatch and asynchronous clocks while preserving measurement fidelity for the later stage-level analysis. Appendix~\ref{app:cc_align_details} provides the step-by-step description, equations, and an illustrative alignment example.

\textbf{Alignment identifiability and perturbation robustness.} We validate \cca{} with two checks: whether the recovered offset is distinguishable from competing peaks, and whether small local perturbations materially change interval-level attribution. Identifiability is measured by
\begin{equation}
    \Delta R = R(\tau^*) - R(\tau_2),
\end{equation}
where $\tau_2$ is the best local peak outside a guard band around $\tau^*$. Larger $\Delta R$ means better peak separation. Robustness is measured by perturbing each trace around its own recovered offset with six shifts, $\delta \in \{-h,-0.5h,-0.25h,+0.25h,+0.5h,+h\}$, where
\begin{equation}
    h=\operatorname{median}_i\left(t^{PMC}_{i+1}-t^{PMC}_i\right)
\end{equation}
is the median periodic-PMC interval in that trace, and reporting
\begin{equation}
    D_{p95}(\delta)=p95_i\left(\frac{|E_i(\tau^*+\delta)-E_i(\tau^*)|}{E_i(\tau^*)}\right).
\end{equation}
Physically, $\Delta R$ captures how uniquely the aligned PMC--power temporal pattern stands out from competing offsets, whereas $D_{p95}(\delta)$ captures how sensitive interval-level energy attribution is to local timing perturbations around $\tau^*$. Table~\ref{tab:cc_align_validation} summarizes representative CPU/GPU/NPU traces from OnePlus~13T and Orange Pi~5 Plus. Across them, \cca{} consistently recovers a preferred peak with non-zero $\Delta R$, while the reported $p95$ interval-energy drift stays within 11.7\%--26.5\%. Appendix~\ref{app:cc_align_details} gives the fuller procedure and illustrative traces.

\begin{table}[t]
\centering
\scriptsize
\setlength{\tabcolsep}{3pt}
\caption{Representative \cca{} validation results on synchronized CPU/GPU/NPU traces. Larger $\Delta R$ is better, while smaller $D_{p95}(\delta)$ is better.}
\label{tab:cc_align_validation}
\begin{tabularx}{\columnwidth}{@{}>{\raggedright\arraybackslash}p{0.47\columnwidth} >{\raggedleft\arraybackslash}p{0.21\columnwidth} >{\raggedleft\arraybackslash}X@{}}
\toprule
\textbf{Deployment} & \makecell[c]{$\Delta R$ $\uparrow$} & \makecell[c]{$D_{p95}(\delta)$ $\downarrow$} \\
\midrule
\makecell[l]{OnePlus 13T / CPU} & 686.95 & 0.120 \\
\makecell[l]{OnePlus 13T / GPU} & 1434.72 & 0.165 \\
\makecell[l]{OnePlus 13T / NPU} & 944.21 & 0.150 \\
\makecell[l]{Orange Pi 5 Plus / CPU} & 133.82 & 0.117 \\
\makecell[l]{Orange Pi 5 Plus / GPU} & 1879.52 & 0.144 \\
\bottomrule
\end{tabularx}
\end{table}

\begin{table}[t]
\centering
\footnotesize
\caption{CPU/GPU PMC events interpreted later on Orange Pi 5 Plus~\cite{arm_ddi0487,arm_mali_g610}.}
\label{tab:pmc_def}
\begin{tabularx}{\columnwidth}{@{}>{\raggedright\arraybackslash}p{0.34\columnwidth} >{\raggedright\arraybackslash}X@{}}
\toprule
\textbf{Counter Name} & \textbf{Meaning} \\
\midrule
\texttt{INST\_RETIRED} & Total number of instructions retired by the CPU pipeline during the measured code region \\
\texttt{CPU\_CYCLES} & Total core clock cycles elapsed during the measured execution interval \\
\texttt{L2D\_CACHE\_REFILL} & Number of L2 data-cache refill events, indicating that data must be fetched again from a lower memory level \\
\texttt{STALL\_FRONTEND} & Cycles in which the frontend cannot provide instructions fast enough because of fetch or decode pressure \\
\texttt{STALL\_BACKEND} & Cycles in which the backend cannot make forward progress because of execution-resource or data-dependency stalls \\
\midrule
\texttt{Arithmetic FMA pipe instructions} & Number of fused multiply-add instructions executed in the GPU arithmetic pipeline \\
\texttt{Average cycles per non-fragment thread} & Average cycle cost of each non-fragment thread, reflecting how long compute threads remain resident on the GPU \\
\texttt{Command stream 0 wait stall cycles} & Number of cycles in which command stream 0 is stalled in a wait state instead of making execution progress \\
\texttt{Output external read bytes} & Number of bytes read from external memory by the GPU output path, reflecting off-chip memory traffic \\
\bottomrule
\end{tabularx}
\end{table}


\section{Experimental Setup and Findings}
\label{sec:benchmark_design}

This section instantiates the benchmark on concrete platforms and framework backends. We first describe the experimental setup and then present the main findings, moving from the global deployment landscape to deeper framework- and LLM-specific analyses.

\begin{figure*}[!t]
\centering
\includegraphics[width=\textwidth]{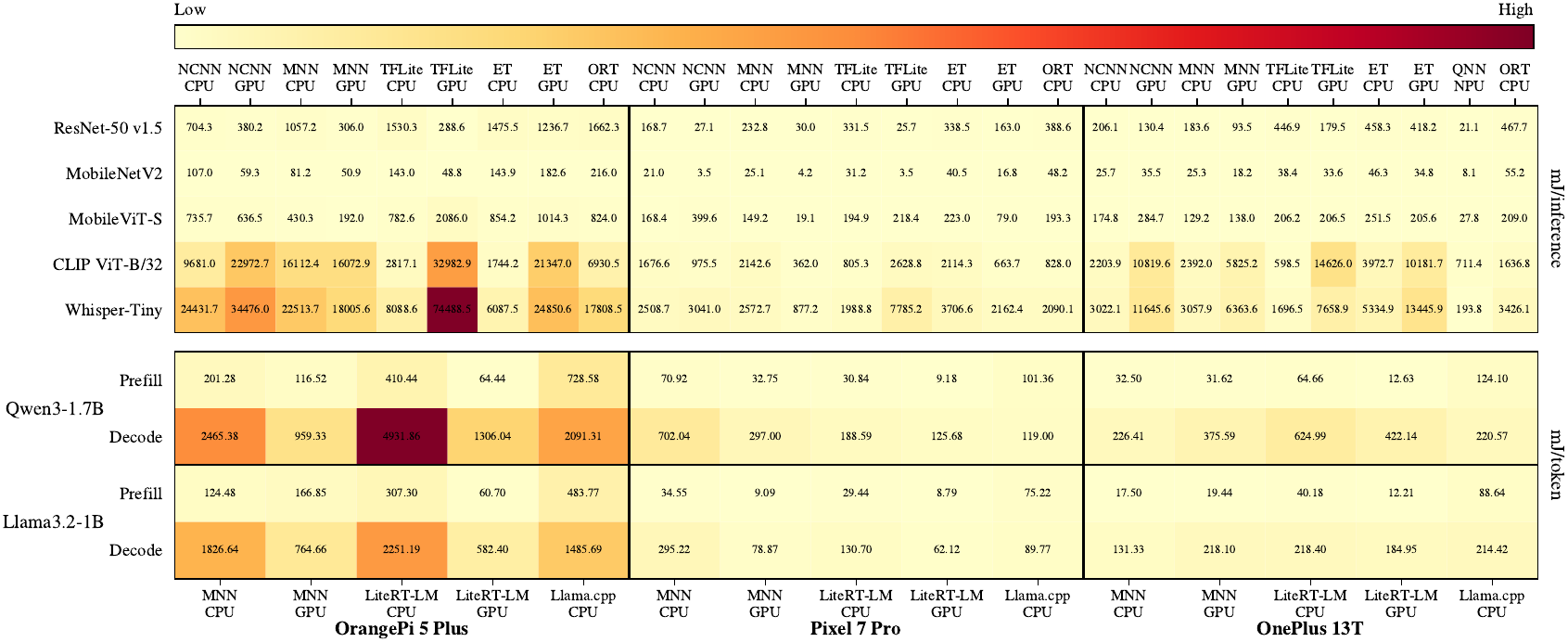}
\caption{Energy landscape across representative task-qualified deployments. Vision/audio: mJ/inference; LLM prefill/decode: mJ/token. The LLM rows use a separate color scale from the vision/audio rows, so colors are not comparable across these blocks (ET: ExecuTorch; ORT: ONNX Runtime).}
\label{fig:multi_device_energy_heatmap}
\end{figure*}

\subsection{Experimental Setup}
\label{sec:experimental_setup}

Our evaluation covers representative on-device inference frameworks from major maintainers, including MNN~\cite{alibaba2020mnn} and MNN-LLM~\cite{Wang2024MNNLLM}, TFLite~\cite{tensorflow2015-whitepaper} and LiteRT-LM~\cite{litertlm}, NCNN~\cite{ncnn}, ExecuTorch~\cite{executorch}, ONNX Runtime~\cite{onnxruntime}, llama.cpp~\cite{llamacpp}, and QAIRT SDK~\cite{qualcomm_neural_processing_sdk}. The execution backends are framework-specific rather than uniform across all GPU paths. In particular, the GPU backends used in our evaluation are OpenCL for MNN/TFLite and Vulkan for NCNN/ExecuTorch, while QAIRT SDK provides the QNN NPU backend when supported. Together, these frameworks cover central processing unit (CPU), mobile graphics processing unit (GPU), and Qualcomm neural processing unit (NPU) inference paths depending on backend availability.

To facilitate better visualization, the kernel-level PMC curves in this section, including Figures
\ref{fig:framework_release_perf_energy}\subref{fig:opencl_one_loop_compact_timeline}, \ref{fig:llamacpp_llm_quant_tradeoff}\subref{fig:llamacpp_qbit_operator_pmc_power_prefill_decode} and~\ref{fig:dvfs_pmc_power}, are computed using the repeated-run fitting procedure in Appendix~\ref{app:sub_ms_pmc_recovery}, rather than directly sampled sub-ms PMC traces.  

\begin{table}[!b]
  \centering
  \caption{Test-device hardware configuration}
  \label{tab:device_soc_spec}
  \small
  \setlength{\tabcolsep}{4pt}
  \begin{tabularx}{\columnwidth}{
    >{\raggedright\arraybackslash}p{0.18\columnwidth}
    >{\raggedright\arraybackslash}p{0.22\columnwidth}
    >{\raggedright\arraybackslash}X
  }
    \toprule
    Device & SoC & Specifications \\
    \midrule
    Orange Pi 5 Plus & RK3588~\cite{rk3588_official} (8nm) & CPU: 4$\times$ Cortex-A76 + 4$\times$ Cortex-A55; GPU: Mali-G610 MP4 \\
    Pixel 7 Pro & Tensor G2~\cite{tensor_g2_official} (4nm) & CPU: 2$\times$ Cortex-X1 + 2$\times$ Cortex-A78 + 4$\times$ Cortex-A55; GPU: Mali-G710 MP7 \\
    OnePlus 13T & Snapdragon 8 Elite~\cite{snapdragon_8_elite_official} (3nm) & CPU: 2$\times$ Oryon Prime + 6$\times$ Oryon Performance; GPU: Adreno 830; NPU: Hexagon \\
    \bottomrule
  \end{tabularx}
\end{table}

Orange Pi 5 Plus runs Ubuntu 22.04, while Pixel 7 Pro and OnePlus 13T run Android 15. All devices are configured with root privileges to enable shell-level access, performance-governor control, and runtime profiling. The later Orange Pi 5 Plus diagnoses use the representative CPU/GPU PMCs listed in Table~\ref{tab:pmc_def}; these counter definitions are derived from the Armv8-A architecture reference manual~\cite{arm_ddi0487} and the Mali-G610 performance-counter reference guide~\cite{arm_mali_g610}, respectively.

\subsection{Main Findings}
\label{sec:main_findings}

This subsection presents the main findings of \msbench{} from coarse-grained deployment outcomes to finer-grained explainable diagnosis. We first map the overall per-inference/per-token energy-cost landscape across models, frameworks, backends, and devices, and then zoom in on three more targeted questions: how framework evolution shifts the throughput--energy operating point, how quantized mobile LLMs exhibit stage-dependent trade-offs, and how stage-aware DVFS exposes additional energy-saving opportunities. Together, these analyses show how synchronized PMC, execution-trace, and power measurements connect global benchmarking results with actionable micro-architectural explanations.

\subsubsection{\textbf{Model--Framework--Device Energy-Cost Landscape}}

Figure~\ref{fig:multi_device_energy_heatmap} provides a global overview of energy costs prior to deeper analysis. Consistent with the reporting guidelines in Section~\ref{sec:overview}, it visualizes only task-qualified deployments in the main benchmark. The figure reports vision and audio workloads in mJ/inference together with stage-separated LLM prefill and decode energy in mJ/token. It thus presents a deployment-level energy-cost perspective rather than a plot of throughput--energy trade-off. One structural fact is immediately apparent: the energy range spans more than three orders of magnitude, showing that deployment cost is determined jointly by model, framework, backend, and device -- not by model family alone.

\begin{figure}[t]
\centering
\includegraphics[width=\linewidth]{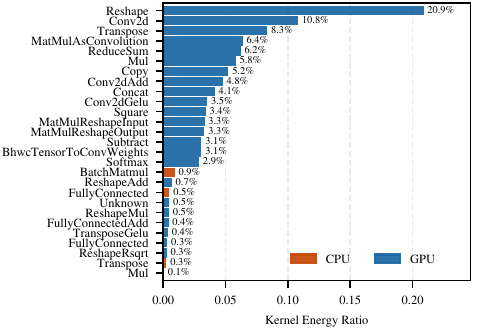}
\caption{Kernel-level energy shares of Whisper-Tiny on CPU and GPU. Energy is aggregated over synchronized kernel execution intervals.}
\label{fig:whisper_operator_energy_share_cpu_gpu}
\end{figure}

\textbf{Deployment-level landscape.}
When a mature accelerator path exists, GPU or NPU execution can reduce energy cost substantially, but the reduction is not universal. In Figure~\ref{fig:multi_device_energy_heatmap}, the largest measured GPU energy reduction reaches \textbf{12.9$\times$} on Pixel 7 Pro for ResNet-50 v1.5 with TFLite (331.5 $\rightarrow$ 25.7\,mJ/inference), whereas Orange Pi 5 Plus with TFLite on MobileViT-S shows the opposite trend (782.6 $\rightarrow$ 2086.0\,mJ/inference), indicating that backend maturity and kernel coverage still dominate the realized operating point. The same deployment specificity appears on dedicated accelerators: on OnePlus 13T, the QNN NPU backend is consistently among the lowest-energy-cost measured backends in Figure~\ref{fig:multi_device_energy_heatmap}. More broadly, however, the realized reduction still depends on the concrete framework--backend--device mapping rather than on accelerator availability alone.

\textbf{Illustrative execution-level diagnosis.}
Figures~\ref{fig:multi_device_energy_heatmap} and~\ref{fig:whisper_operator_energy_share_cpu_gpu} further show that Whisper-Tiny remains energy-hungry even when an accelerator path is exposed. In Figure~\ref{fig:whisper_operator_energy_share_cpu_gpu}, the kernel-level energy shares are produced by \eperf{}: it collects executed kernel intervals on the synchronized timeline and then aggregates the aligned power samples over each interval to recover kernel-local energy. Here, kernel refers to the executed kernel slices on the synchronized timeline rather than to an abstract kernel definition. On the measured GPU path, the recovered energy is fragmented across executed \texttt{Reshape}, \texttt{Conv2D}, \texttt{Transpose}, and a long tail of additional kernel intervals rather than being concentrated in a compact set of dense kernels, which is consistent with layout conversion, data movement, and fallback overheads. Figure~\ref{fig:multi_device_energy_heatmap} also reveals a related asymmetry for LLM inference: decode is consistently more expensive than prefill, GPU gains remain stage- and framework-dependent, and no NPU path is exposed in the current mobile LLM stack.

\textbf{Key takeaway.}
The global energy landscape is determined by concrete deployments rather than by model family alone: backend maturity, kernel coverage, and stage-specific execution behavior strongly shape the realized operating point.


\subsubsection{\textbf{Framework Evolution on Energy Efficiency}}

\begin{figure}[!t]
\centering
\begin{subfigure}[t]{\linewidth}
\centering
\includegraphics[width=0.8\linewidth]{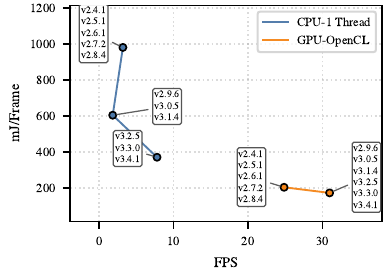}
\caption{MNN CPU vs. OpenCL trade-off across releases.}
\label{fig:mnn_cpu_opencl_tradeoff_compact}
\end{subfigure}
\vspace{0.5em}
\begin{subfigure}[t]{\linewidth}
\centering
\includegraphics[width=0.92\linewidth]{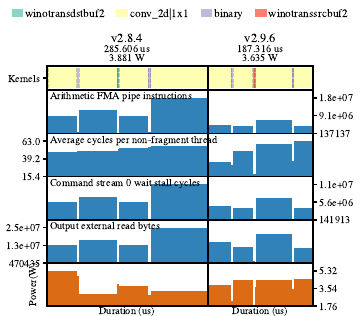}
\caption{Representative OpenCL kernel timeline.}
\label{fig:opencl_one_loop_compact_timeline}
\end{subfigure}
\caption{MNN release-level throughput--energy trade-offs, with a representative synchronized OpenCL kernel interval.}
\label{fig:framework_release_perf_energy}
\end{figure}

\begin{figure*}[!t]
\centering
\begin{minipage}[t]{0.45\textwidth}
\centering
\vspace{0pt}%
\begin{subfigure}[t]{0.48\linewidth}
\centering
\includegraphics[width=\linewidth]{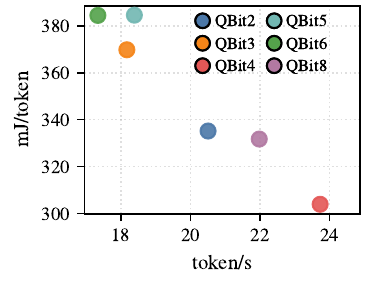}
\caption{llama.cpp prefill.}
\label{fig:llamacpp_llm_quant_tradeoff_cpu_prefill}
\end{subfigure}
\hfill
\begin{subfigure}[t]{0.48\linewidth}
\centering
\includegraphics[width=\linewidth]{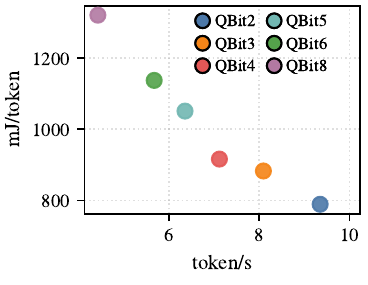}
\caption{llama.cpp decode.}
\label{fig:llamacpp_llm_quant_tradeoff_cpu_decode}
\end{subfigure}

\vspace{0.1em}

\begin{subfigure}[t]{0.48\linewidth}
\centering
\includegraphics[width=\linewidth]{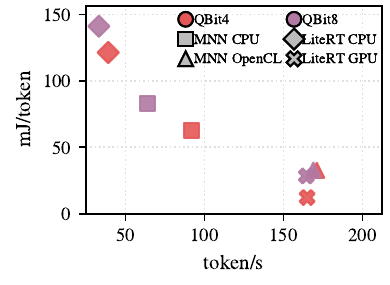}
\caption{MNN/LiteRT prefill.}
\label{fig:orangepi5plus_llama32_mnn_litert_tradeoff_prefill}
\end{subfigure}
\hfill
\begin{subfigure}[t]{0.48\linewidth}
\centering
\includegraphics[width=\linewidth]{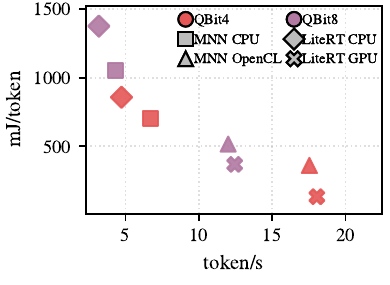}
\caption{MNN/LiteRT decode.}
\label{fig:orangepi5plus_llama32_mnn_litert_tradeoff_decode}
\end{subfigure}
\end{minipage}
\hfill
\begin{minipage}[t]{0.52\textwidth}
\centering
\vspace{0pt}%
\begin{subfigure}[t]{\linewidth}
\centering
\includegraphics[width=\linewidth]{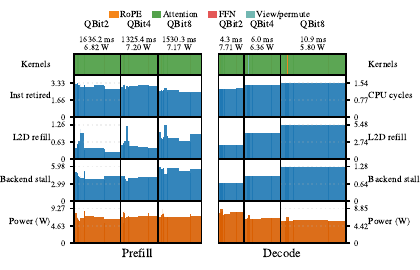}
\caption{Representative Layer-3 PMC/power traces. Within each row, subplots use consistent axis units and scale ranges.}
\label{fig:llamacpp_qbit_operator_pmc_power_prefill_decode}
\end{subfigure}
\end{minipage}
\caption{Stage-dependent throughput--energy trade-offs of quantized \texttt{Llama3.2-1B} inference across llama.cpp, MNN, and LiteRT, with representative Layer-3 PMC/power traces.}
\label{fig:llamacpp_llm_quant_tradeoff}
\end{figure*}

Figure~\ref{fig:framework_release_perf_energy} compares the release-level throughput--energy characteristics of MNN on Orange Pi 5 Plus with ResNet-50 v1.5 at two complementary analysis levels. The trend on OpenCL show that newer releases move toward a better operating point with both higher FPS and lower mJ/frame. Figure~\ref{fig:framework_release_perf_energy}\subref{fig:mnn_cpu_opencl_tradeoff_compact} reports aggregate release-level trade-off points, whereas Figure~\ref{fig:framework_release_perf_energy}\subref{fig:opencl_one_loop_compact_timeline} provides one representative kernel-level slice used only for explanation.
Appendix~\ref{app:framework_version_evolution_full} provides the complete multi-framework version-evolution sweeps for MNN, NCNN, and TFLite on both OnePlus 13T and Orange Pi 5 Plus; we highlight the MNN/OpenCL case here because it exhibits a clear release-to-release shift and admits a synchronized kernel-level explanation.

\textbf{OpenCL kernel-level analysis.}
To explain this shift, we use \eperf{} to compare two releases with a large gap, v2.8.4 and v2.9.6, by synchronizing kernel profiling, GPU PMC collection, and power tracing on one timeline. In the representative kernel interval shown in Figure~\ref{fig:framework_release_perf_energy}\subref{fig:opencl_one_loop_compact_timeline}, the annotated kernel duration shortens from 285.606\,\textmu s to 187.316\,\textmu s, while the average power decreases from 3.881 \,W to 3.635\,W. As in Section~\ref{sec:temporal_alignment_and_data_fusion}, the corresponding kernel-local energy interpretation is obtained by aggregating the synchronized power samples over that displayed execution interval rather than by direct per-kernel power sensing. Figure~\ref{fig:framework_release_perf_energy}\subref{fig:opencl_one_loop_compact_timeline} should therefore be read as an illustrative kernel-local explanation of the release-level shift shown in Figure~\ref{fig:framework_release_perf_energy}\subref{fig:mnn_cpu_opencl_tradeoff_compact}, rather than as a restatement of the aggregate FPS/mJ-frame metrics. 

Within that representative interval, PMC traces show that v2.8.4 is less efficient because it executes more \texttt{Arithmetic FMA pipe instructions} and \texttt{Average cycles per non-fragment thread}, incurs more \texttt{Command stream 0 wait stall cycles}, and generates higher \texttt{Output external read bytes}. Together, these counters indicate higher arithmetic overhead, longer thread residency, more unproductive wait time, and heavier off-chip traffic. Appendix~\ref{app:mnn_opencl_c8h1w4} provides a source-level analysis of how the rewrite of the \texttt{conv\_2d\_1x1\_c8h1w4} kernel attributing to this improvement. Framework version iterations and internal kernel rewrites can substantially modify arithmetic efficiency, off-chip memory traffic, and pipeline stall behaviors, thereby reshaping latency–energy operating points even on completely fixed hardware. Accordingly, framework upgrades cannot be assumed to bring universal performance or energy gains, and thus demand thorough empirical validation.

\textbf{Key takeaway.}
Identical model and hardware do not guarantee consistent energy-latency behavior, as framework implementation differences alone can alter critical operating points.
\subsubsection{\textbf{Quantized LLMs Exhibit Stage-Dependent Throughput--Energy Trade-offs}}

Figure~\ref{fig:llamacpp_llm_quant_tradeoff} summarizes the stage-level performance--energy characteristics of quantized \texttt{Llama3.2-1B} inference on Orange Pi 5 Plus. The four trade-off subplots report throughput and mJ/token across llama.cpp, MNN, and LiteRT configurations, while Figure~\ref{fig:llamacpp_llm_quant_tradeoff}\subref{fig:llamacpp_qbit_operator_pmc_power_prefill_decode} provides one illustrative Layer-3 interval for diagnosis. All low-bit points shown here were validated against MMLU Lite. Supplementary aggregated CPU accuracy results for representative quantized configurations are provided in Appendix~\ref{app:quantized_llm_accuracy}.

\textbf{The throughput-energy trade-off changes across stages.} Figure~\ref{fig:llamacpp_llm_quant_tradeoff}\subref{fig:llamacpp_llm_quant_tradeoff_cpu_prefill} and Figure~\ref{fig:llamacpp_llm_quant_tradeoff}\subref{fig:llamacpp_llm_quant_tradeoff_cpu_decode} show that the optimal bit width differs between prefill and decode, while Figure~\ref{fig:llamacpp_llm_quant_tradeoff}\subref{fig:orangepi5plus_llama32_mnn_litert_tradeoff_prefill} and Figure~\ref{fig:llamacpp_llm_quant_tradeoff}\subref{fig:orangepi5plus_llama32_mnn_litert_tradeoff_decode} show that the best operating point also depends on runtime support. Figure~\ref{fig:llamacpp_llm_quant_tradeoff}\subref{fig:llamacpp_qbit_operator_pmc_power_prefill_decode} then provides one illustrative Layer-3 explanation for the llama.cpp trend rather than a second copy of the stage-level metric.

\textbf{Prefill stage analysis.}
In the stage-level prefill trade-off plot, \texttt{QBit4} provides the best observed throughput--energy operating point among the shown llama.cpp variants, whereas \texttt{QBit2} and \texttt{QBit8} occupy slower and/or more energy-hungry points. The illustrative Layer-3 interval traces provide a qualitative explanation of this pattern: \texttt{QBit2} shows higher \texttt{INST\_RETIRED} and \texttt{CPU\_CYCLES}, consistent with extra low-bit decoding overhead, whereas \texttt{QBit8} exhibits heavier cache and stall pressure through elevated \texttt{L2D\_CACHE\_REFILL}, \texttt{STALL\_FRONTEND}, and \texttt{STALL\_BACKEND}. \texttt{QBit4} therefore balances execution overhead and cache efficiency more effectively in prefill. Across MNN and LiteRT-LM, the same plot shows a clear runtime effect: GPU-backed deployments define the best frontier, with LiteRT GPU \texttt{QBit4} minimizing mJ/token and MNN/OpenCL \texttt{QBit4} reaching slightly higher throughput at a somewhat higher energy cost, while both CPU paths are markedly slower and more energy-hungry.

\textbf{Decode stage analysis.}
In the stage-level decode trade-off plot, \texttt{QBit2} provides the best observed operating point among the shown llama.cpp variants, while \texttt{QBit4} and especially \texttt{QBit8} move toward lower throughput and higher mJ/token. The illustrative Layer-3 traces suggest why this ordering emerges: decode is governed mainly by cache-refill overhead and backend stalls, \texttt{QBit8} shows the heaviest \texttt{CPU\_CYCLES}, \texttt{L2D\_CACHE\_REFILL}, and \texttt{STALL\_BACKEND} activity, \texttt{QBit4} mitigates part of this pressure, and \texttt{QBit2} benefits from the most compact weight representation. The MNN/LiteRT-LM decode plot shows an even sharper runtime separation: LiteRT GPU \texttt{QBit4} provides the best observed operating point, MNN/OpenCL \texttt{QBit4} remains the second-best GPU point, and both \texttt{QBit8} variants shift leftward and upward toward lower throughput and higher mJ/token. In contrast, the CPU-backed MNN and LiteRT-LM points remain far slower and substantially more energy-hungry in decode than their GPU-backed counterparts.

\textbf{Key takeaway.}
There is no universally optimal quantization bit width for mobile LLM inference: prefill favors \texttt{QBit4} because it better balances execution overhead and cache efficiency, whereas decode favors \texttt{QBit2} because it minimizes memory traffic and backend stalls. In practice, the choice of quantization bit width should jointly consider energy cost, throughput (TPS), and accuracy, which also highlights improved low-bit quantization algorithms as an important direction for future research.

\subsubsection{\textbf{Default DVFS Leaves a Large Energy-Saving Opportunity for Mobile LLMs}}


To characterize DVFS sensitivity, we do not exhaustively sweep all hardware-supported operating points. Instead, we sample a limited set of coordinated medium- and high-frequency CPU/GPU/DDR settings and measure each point under the benchmark-wide LLM runtime protocol with frequencies fixed before inference. The point labeled \textit{Default DVFS} denotes the observed operating point under the system's online governor rather than a manually fixed frequency tuple.

\begin{figure}[!t]
\centering
\begin{subfigure}[t]{\linewidth}
\centering
\includegraphics[width=\linewidth]{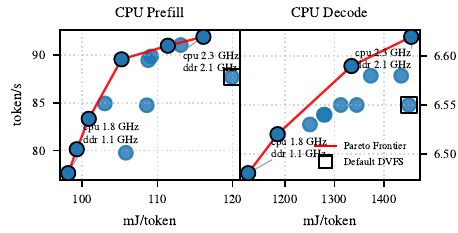}
\caption{CPU prefill/decode sampled non-dominated settings.}
\label{fig:all_models_cpu_prefill_decode_throughput_vs_mj_per_token}
\end{subfigure}

\vspace{0.25em}

\begin{subfigure}[t]{\linewidth}
\centering
\includegraphics[width=\linewidth]{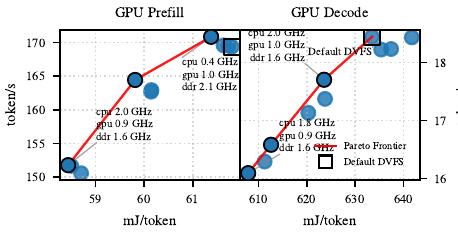}
\caption{GPU prefill/decode sampled non-dominated settings.}
\label{fig:all_models_gpu_prefill_decode_throughput_vs_mj_per_token}
\end{subfigure}
\caption{DVFS trade-offs of mobile LLM inference on Orange Pi 5 Plus under sampled settings.}
\label{fig:dvfs_frontier}
\end{figure}

Figure~\ref{fig:dvfs_frontier}\subref{fig:all_models_cpu_prefill_decode_throughput_vs_mj_per_token} and Figure~\ref{fig:dvfs_frontier}\subref{fig:all_models_gpu_prefill_decode_throughput_vs_mj_per_token} reveal a  CPU--GPU asymmetry. On CPU, the system-default DVFS point is dominated in both prefill and decode: sampled fixed settings achieve both higher throughput and lower mJ/token. The sampled CPU Pareto frontier quantifies the trade-off between throughput and per-token energy cost. In prefill, moving from the highest-throughput sampled frontier point to the lowest-energy-cost one would reduce throughput by roughly 15\% while reducing mJ/token by about 19\%; in decode, the same shift would cost only about 2\% throughput while reducing mJ/token by about 24\%. On GPU, by contrast, the default DVFS point already lies close to the sampled Pareto frontier, and in decode it is nearly on the highest-throughput frontier point. The remaining GPU tuning room is therefore smaller: the lowest-energy-cost sampled frontier point reduces mJ/token by only about 5\% at the cost of roughly 11--13\% throughput in prefill and decode. This contrast indicates that the substantial untapped DVFS opportunity in Figure~\ref{fig:dvfs_frontier} is primarily on the CPU/DDR path, motivating the PMC-guided diagnosis below.

\begin{figure*}[!t]
\centering
\includegraphics[width=0.9\textwidth]{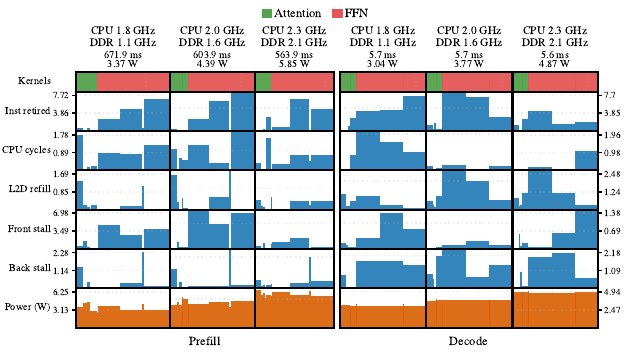}
\caption{Representative PMC/power traces under coordinated CPU/DDR DVFS settings for prefill and decode. Within each row, subplots use consistent axis units and scale ranges.}
\label{fig:dvfs_pmc_power}
\end{figure*}

\textbf{Analysis of the sampled trade-off in the decode stage.}
As shown in the decode trace of Figure~\ref{fig:dvfs_pmc_power}, increasing the CPU/DDR frequency pair from 1.8/1.1 to 2.3/2.1\,GHz barely reduces the representative kernel time from 5.7 to 5.6\,ms, while average power rises from 3.04 to 4.87\,W. The implied interval energy therefore increases from 17.3 to 27.3\,mJ, a $1.57\times$ increase for only a 1.8\% latency reduction. Persistent \texttt{L2D\_CACHE\_REFILL} and \texttt{STALL\_BACKEND} events show that decode remains bottlenecked by data starvation and backend stalls; DDR scaling helps only partially, so further CPU upscaling mostly increases dynamic power and energy instead of throughput.

\textbf{Analysis of the sampled trade-off in the prefill stage.}
As shown in the prefill trace of Figure~\ref{fig:dvfs_pmc_power}, prefill behaves differently: increasing the CPU/DDR frequency pair from 1.8/1.1 to 2.3/2.1\,GHz reduces the representative kernel time from 671.9 to 563.9\,ms, indicating a larger compute-intensive component, but persistent \texttt{L2D\_CACHE\_REFILL}, \texttt{STALL\_FRONTEND}, and \texttt{STALL\_BACKEND} events remain while average power rises from 3.37 to 5.85\,W. The corresponding interval energy increases from 2.26 to 3.30\,J, or $1.46\times$, while latency decreases by 16.1\%. Prefill therefore benefits more from frequency scaling than decode in terms of latency, yet the energy calculation still shows diminishing returns once memory and stall pressure dominate.

\textbf{Key takeaway.}
Taken together, Figures~\ref{fig:dvfs_frontier} and~\ref{fig:dvfs_pmc_power} show that the DVFS opportunity is stage-specific rather than a single universally optimal frequency setting. Prefill can benefit from moderate CPU/DDR scaling because it retains a larger compute component, whereas decode remains limited mainly by data supply and backend stalls, making aggressive CPU upscaling translate mostly into higher energy. Stage-aware DVFS should therefore choose coordinated operating points per stage, trading small throughput reductions for much larger energy savings when the dominant bottleneck is memory access or stalls.


\section{Implementation and Overhead}
\label{sec:implementation_overhead}

\subsection{Implementation}
\label{sec:implementation}
We implement \eperf{} as a Perfetto-based prototype, which consists of an offline alignment module and an online tracing runtime. The current prototype is composed of three components: an offline \cca{} module in Python (254 lines of code), an online tracing runtime in C++ (4,140 lines of code), and benchmark/orchestration code in Python (about 1,578 lines of code). Specifically, the runtime supports both source-modified and shim-bridged profiler integrations, and normalizes PMC streams, kernel intervals, and synchronized external power samples into a unified trace anchored to \texttt{CLOCK\_MONOTONIC}. This normalization ensures that a consistent analysis workflow can be applied across CPU, GPU, and NPU backends.

Built on top of Perfetto~\cite{perfetto}, the runtime leverages lightweight hooking and profiling adapters, including Dobby~\cite{dobby}, Android bytehook/shadowhook~\cite{shadowhook}, and accelerator-specific profiling interfaces. Collectively, these components cover the entire workflow of the prototype, encompassing trace alignment, PMC data collection, kernel event capture, trace export, and synchronized benchmark orchestration across the evaluated CPU, GPU, and NPU backends.


\subsection{Overhead Considerations}
\label{sec:overhead}

\eperf{} keeps tracing-side work off the inference critical path by limiting fast-path hooks to compact metadata capture and deferring clock conversion, serialization, and alignment to asynchronous/offline stages. We evaluate end-to-end latency overhead on ResNet-50 v1.5 by comparing the full tracing path (\emph{enabled}: hook/shim event capture + PMC collection + Perfetto export) against a no-tracing baseline (\emph{disabled}) under the same inference configuration. Across Orange Pi 5 Plus and OnePlus 13T CPU/GPU/NPU paths, enabled and disabled latency remains close (Orange Pi CPU: 314.429 vs. 315.384\,ms; Orange Pi GPU: 30.709 vs. 30.816\,ms; OnePlus CPU: 288.006 vs. 288.394\,ms; OnePlus GPU: 22.091 vs. 21.599\,ms; OnePlus NPU: 12.578 vs. 13.209\,ms), indicating no material performance slowdown in these representative deployments.

For power overhead, we measure producer-side perturbation under the same workload (external power at 100\,kHz; Perfetto-exported PMC streams at 100\,Hz). Added tracing power stays below 0.22\,W in all tested settings: CPU-only tracing is 46.7\,mW (Orange Pi), 199.2\,mW (OnePlus), and 147.8\,mW (Pixel 7 Pro); enabling GPU tracing yields 76.4, 202.3, and 151.6\,mW; enabling NPU tracing on OnePlus reaches 217.3\,mW. Overall, tracing overhead is modest for the tested configurations, while still potentially platform-dependent. Taken together, the latency and power measurements indicate that \eperf{} does not introduce excessive inference-time overhead for the evaluated deployments.

\section{Related Work}

\noindent\textbf{Benchmark suites and energy reporting.}
Classic heterogeneous benchmarks such as Rodinia~\cite{che2009rodinia} and Parboil~\cite{stratton2012parboil} target architecture evaluation, while device-level suites such as AI Benchmark~\cite{ignatov2018ai}, Geekbench~\cite{geekbench6}, AnTuTu~\cite{antutu}, and MLPerf Inference~\cite{reddi2022mlperf} emphasize end-to-end scores, latency, throughput, and standardized inference reporting. Recent efforts such as MLPerf Power~\cite{tschand2025mlperf} and AIEnergy~\cite{tu2025aienergy} extend this line with aggregate energy measurement. Together, these benchmarks answer \emph{how fast} a workload runs and, increasingly, \emph{how much} energy it consumes, but not \emph{why} a given deployment lands at a particular throughput--energy operating point. In particular, they do not combine high-rate external power monitoring with synchronized CPU/GPU/NPU PMC and kernel traces, and therefore do not support explainability-oriented diagnosis on heterogeneous mobile SoCs.

\noindent\textbf{Profiling and tracing infrastructure.}
Existing profiling and tracing tools improve observability for individual runtimes or accelerators, but they remain fragmented and do not provide synchronized, cross-framework measurement for explainable energy diagnosis on heterogeneous mobile SoCs. Representative examples include Perfetto~\cite{perfetto} for system tracing, Simpleperf~\cite{simpleperf} for Android CPU profiling, libGPUCounters~\cite{libgpucounters} for Mali GPU PMCs, and vendor tools such as Snapdragon Profiler~\cite{snapdragon_profiler} and Hexagon Profiler~\cite{hexagon_profiler} for accelerator monitoring. Recent work further shows that fine-grained runtime profiling can be improved inside a specific inference stack. ProfInfer~\cite{zou2026profinfer} dynamically attaches probes to llama.cpp-like runtime functions and combines them with Linux \texttt{perf} to expose token-, graph-, kernel-, and scheduler-level traces together with per-kernel PMCs, while nnPerf~\cite{chu2023nnperf} analyzes DNN inference latency by instrumenting runtime execution behavior on mobile platforms. These tools improve runtime observability, but they are not built for explainable energy diagnosis: most target a single engine, accelerator, or subsystem and do not align external power with CPU/GPU/NPU PMCs and kernel evidence across frameworks. By contrast, \eperf{} aligns heterogeneous backend PMCs, kernel events, and high-rate external power on a shared timeline, turning throughput--energy results from black-box scores into diagnosable evidence of where energy is spent and why a deployment reaches a given operating point.


\section{Discussion}
\label{sec:discussion}

\textbf{Scope and generality.}
\msbench{} is designed as an explainable deployment benchmark, rather than a claim of a universal energy ranking across all mobile AI platforms. The absolute throughput and energy numbers reported herein depend on the concrete device, framework version, backend coverage, quantization format, and runtime policy. Similarly, the fine-grained PMC interpretations in Section~\ref{sec:framework} and Section~\ref{sec:main_findings} should be understood as device-local diagnoses, grounded in the exposed counters of the evaluated platforms, rather than as proof that identical micro-architectural mechanisms apply to every SoC. In this regard, the primary value of \msbench{} lies not in a fixed leaderboard, but in a reproducible benchmark for connecting deployment-level outcomes with synchronized low-level evidence.

\textbf{Practical implications and limitations.}
The synchronized PMC–power traces produced by \msbench{} enable both system optimization and comparative analysis. Operator-level energy attribution helps developers prioritize kernel optimizations, while stage-wise diagnosis supports adaptive runtime strategies such as stage-aware quantization and DVFS, instead of naive uniform frequency scaling.
Nevertheless, our benchmark still faces inherent limitations. Many accelerator PMCs remain vendor-locked and incompletely exposed, and heterogeneous profiling interfaces across modern NPUs hinder universal compatibility. Furthermore, the external high-rate power monitor provides accurate ground truth yet is impractical for large-scale on-device deployment.
Accordingly, future work will extend \msbench{} to additional NPU architectures, broader mobile OS ecosystems, more diverse LLM workloads, and lightweight online energy estimation modules.


\section{Conclusion}
\label{sec:conclusion}

This paper presented \msbench, an explainable energy benchmark for on-device AI, together with \eperf, a measurement tool for external power--system trace alignment and accelerator-side PMC/kernel collection on heterogeneous mobile SoCs. By defining deployment-level comparisons across representative vision, audio, and LLM workloads, the benchmark moves beyond aggregate latency and energy reporting toward evidence-based diagnosis grounded in aligned PMC, kernel, and external-power evidence.

Our study shows that deployment energy cost is highly configuration-specific: mature accelerator paths can offer large reductions, but backend maturity, operator coverage, quantization choices, and DVFS policy all strongly shape the final operating point. The synchronized tracing view further enables PMC-guided explanations for these differences and suggests actionable directions for framework evolution and stage-aware LLM optimization.

\end{sloppypar}


\clearpage
\bibliographystyle{plain}
\bibliography{references}

\clearpage
\appendix
\setcounter{equation}{0}
\setcounter{figure}{0}
\setcounter{table}{0}
\numberwithin{equation}{section}
\numberwithin{figure}{section}
\numberwithin{table}{section}

\section{Supplementary Benchmarking Results}
\label{app:supplementary_tests}

This appendix section consolidates the supplementary experimental material referenced throughout the paper, including the measurement setup, task-qualification summaries, low-bit LLM accuracy checks, and the complete framework version-evolution sweeps across devices.

\subsection{Supplementary Testbed and Collection Procedure}
\label{app:testbed_collection}

\begin{figure}[!t]
\centering
\includegraphics[width=0.95\linewidth]{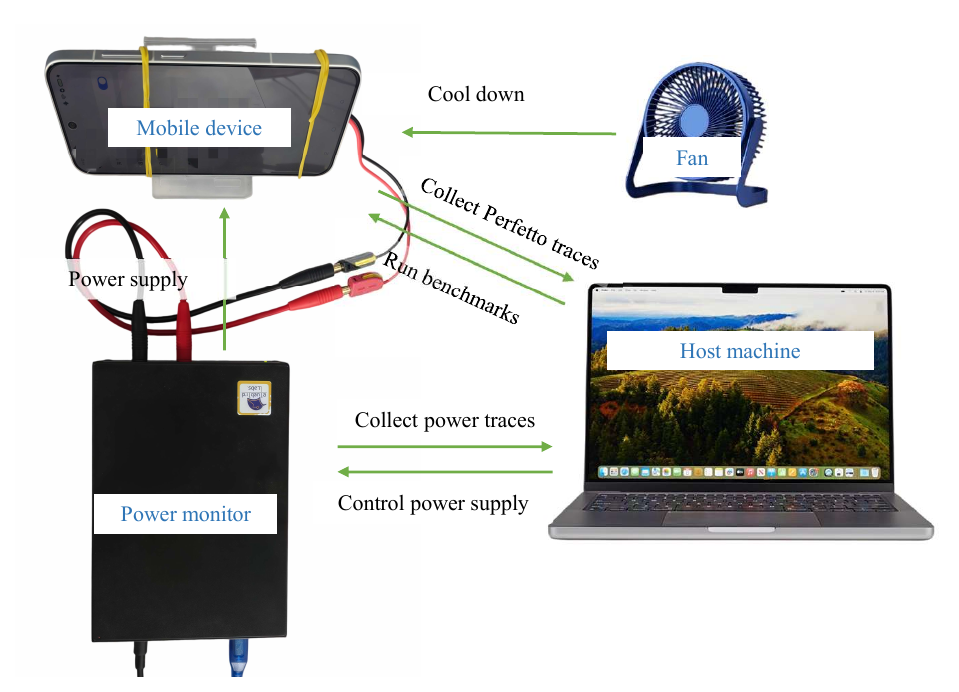}
\caption{Representative smartphone-side testbed for external power measurement.}
\label{fig:testbed_photo}
\end{figure}

Figure~\ref{fig:testbed_photo} shows a representative smartphone-side measurement setup that complements the experimental setup in Section~\ref{sec:experimental_setup}. The Android device is powered through the BlueBird BLU 939 external monitor used throughout the paper, so the recorded trace reflects the whole-device power drawn during inference rather than an isolated accelerator-only estimate. In each experiment, the host first configures the target device and backend, then starts the benchmark workload together with the required profiler hooks and external power logging. After the prescribed warm-up runs, we record repeated measured runs under the fixed workload profile of Section~\ref{sec:overview}, insert cooldown intervals between runs, and use an external fan to reduce thermal drift. The raw artifacts retained for each run include the 100\,kHz monitor-side power stream, device-side PMC samples, and kernel or execution-stage records; these traces are then aligned offline by \cca{} and aggregated into the deployment-level energy metrics and representative synchronized PMC/power views reported in the main text.

\subsection{Supplementary Backend Qualification Results}
\label{app:backend_qualification}

Table~\ref{tab:backend_qualification} reports representative floating-point backend qualification results for vision and audio models. The purpose of this validation is to demonstrate backend/model usability: these implementations reach task-usable quality and satisfy the qualification thresholds in Table~\ref{tab:benchmark_models} before any throughput or energy comparison. The values reported here are obtained from CPU-backend validation on OnePlus 13T.

\begin{table}[!t]
\centering
\scriptsize
\setlength{\tabcolsep}{3pt}
\caption{Representative floating-point qualification results.}
\label{tab:backend_qualification}
\begin{tabularx}{\columnwidth}{@{}>{\raggedright\arraybackslash}p{0.16\columnwidth} >{\raggedright\arraybackslash}p{0.29\columnwidth} >{\raggedright\arraybackslash}p{0.17\columnwidth} >{\raggedright\arraybackslash}p{0.14\columnwidth} >{\raggedleft\arraybackslash}X@{}}
\toprule
\textbf{Workload} & \textbf{Model} & \textbf{Framework} & \textbf{Metric} & \textbf{Float Result} \\
\midrule
Vision & MobileViT-S & MNN & Top-1 & 0.7630 \\
Vision & MobileViT-S & NCNN & Top-1 & 0.7758 \\
Vision & MobileViT-S & TFLite & Top-1 & 0.7720 \\
Vision & MobileViT-S & ORT & Top-1 & 0.7786 \\
Vision & MobileViT-S & ET & Top-1 & 0.7758 \\
\midrule
Vision & ResNet-50 v1.5 & MNN & Top-1 & 0.8150 \\
Vision & ResNet-50 v1.5 & NCNN & Top-1 & 0.8000 \\
Vision & ResNet-50 v1.5 & TFLite & Top-1 & 0.8176 \\
Vision & ResNet-50 v1.5 & ORT & Top-1 & 0.8112 \\
Vision & ResNet-50 v1.5 & ET & Top-1 & 0.8132 \\
\midrule
Vision & MobileNetV2 & MNN & Top-1 & 0.7194 \\
Vision & MobileNetV2 & NCNN & Top-1 & 0.7202 \\
Vision & MobileNetV2 & TFLite & Top-1 & 0.7170 \\
Vision & MobileNetV2 & ORT & Top-1 & 0.7176 \\
Vision & MobileNetV2 & ET & Top-1 & 0.7276 \\
\midrule
Vision & CLIP ViT-B/32 & MNN & Top-1 & 0.5900 \\
Vision & CLIP ViT-B/32 & NCNN & Top-1 & 0.5880 \\
Vision & CLIP ViT-B/32 & TFLite & Top-1 & 0.5900 \\
Vision & CLIP ViT-B/32 & ORT & Top-1 & 0.5900 \\
Vision & CLIP ViT-B/32 & ET & Top-1 & 0.6152 \\
\midrule
Audio & Whisper-Tiny & MNN & WER (\%) & 6.5100 \\
Audio & Whisper-Tiny & NCNN & WER (\%) & 6.3800 \\
Audio & Whisper-Tiny & TFLite & WER (\%) & 6.3800 \\
Audio & Whisper-Tiny & ORT & WER (\%) & 6.3800 \\
Audio & Whisper-Tiny & ET & WER (\%) & 6.3800 \\
\bottomrule
\end{tabularx}
\end{table}

\subsection{Quantized LLM Accuracy Summary}
\label{app:quantized_llm_accuracy}

For completeness, Table~\ref{tab:quantized_llm_accuracy} reports the aggregated mean MMLU Lite (5-shot) accuracy of representative CPU-side quantized LLM configurations for the two benchmark LLM families. We unify model naming to the notation used in the main text and report representative llama.cpp, LiteRT-LM, and MNN results. This table complements the stage-level throughput--energy observations in Figure~\ref{fig:llamacpp_llm_quant_tradeoff} by making the quality side of the trade-off explicit.

\begin{table}[!t]
\centering
\scriptsize
\setlength{\tabcolsep}{2pt}
\caption{Supplementary MMLU Lite (5-shot) mean accuracy of representative CPU quantized LLM configurations.}
\label{tab:quantized_llm_accuracy}
\begin{tabularx}{\columnwidth}{@{}>{\raggedright\arraybackslash}p{0.22\columnwidth} >{\raggedright\arraybackslash}p{0.18\columnwidth} >{\raggedright\arraybackslash}p{0.32\columnwidth} >{\raggedleft\arraybackslash}X@{}}
\toprule
\textbf{Model} & \textbf{Framework} & \textbf{Quantization} & \makecell[r]{\textbf{Mean}\\\textbf{Accuracy}} \\
\midrule
Qwen3-1.7B & llama.cpp & \texttt{Q6\_K} & 0.4214 \\
Qwen3-1.7B & llama.cpp & \texttt{Q5\_K\_M} & 0.4106 \\
Qwen3-1.7B & llama.cpp & \texttt{Q4\_K\_M} & 0.3942 \\
Qwen3-1.7B & llama.cpp & \texttt{Q8\_0} & 0.3800 \\
Llama3.2-1B & llama.cpp & \texttt{Q6\_K} & 0.3350 \\
Llama3.2-1B & llama.cpp & \texttt{Q8\_0} & 0.3325 \\
Llama3.2-1B & llama.cpp & \texttt{Q5\_K\_M} & 0.3305 \\
Llama3.2-1B & llama.cpp & \texttt{Q4\_K\_M} & 0.3217 \\
Qwen3-1.7B & llama.cpp & \texttt{Q3\_K\_M} & 0.2910 \\
Llama3.2-1B & llama.cpp & \texttt{Q3\_K\_M} & 0.2802 \\
Llama3.2-1B & LiteRT-LM & \texttt{D-WI8-AFP32} & 0.3495 \\
Qwen3-1.7B & LiteRT-LM & \texttt{D-WI4-AFP32} & 0.3230 \\
Qwen3-1.7B & LiteRT-LM & \texttt{D-WI8-AFP32} & 0.3121 \\
Llama3.2-1B & LiteRT-LM & \texttt{D-WI4-AFP32} & 0.3016 \\
Llama3.2-1B & MNN & \texttt{INT8} & 0.3571 \\
Qwen3-1.7B & MNN & \texttt{INT4} & 0.3361 \\
Qwen3-1.7B & MNN & \texttt{INT8} & 0.3210 \\
Llama3.2-1B & MNN & \texttt{INT4} & 0.3180 \\
Llama3.2-1B & llama.cpp & \texttt{Q2\_K} & 0.2429 \\
Qwen3-1.7B & llama.cpp & \texttt{Q2\_K} & 0.2499 \\
\bottomrule
\end{tabularx}
\end{table}

\subsection{Complete Framework Version-Evolution Sweeps}
\label{app:framework_version_evolution_full}

\begin{figure*}[!t]
\centering
\begin{tabular}{@{}c@{\hspace{0.012\textwidth}}c@{\hspace{0.012\textwidth}}c@{}}
\multicolumn{3}{@{}c@{}}{\textbf{OnePlus 13T}} \\[-0.1em]
\subcaptionbox{MNN.\label{fig:oneplus13t_mnn_versions_tradeoff}}[0.31\textwidth]{%
\includegraphics[width=\linewidth]{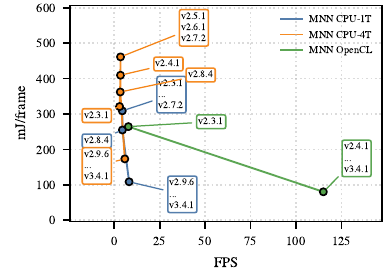}} &
\subcaptionbox{NCNN.\label{fig:oneplus13t_ncnn_versions_tradeoff}}[0.31\textwidth]{%
\includegraphics[width=\linewidth]{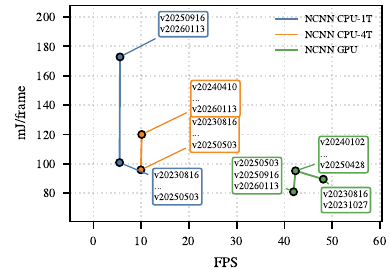}} &
\subcaptionbox{TFLite.\label{fig:oneplus13t_tflite_versions_tradeoff}}[0.31\textwidth]{%
\includegraphics[width=\linewidth]{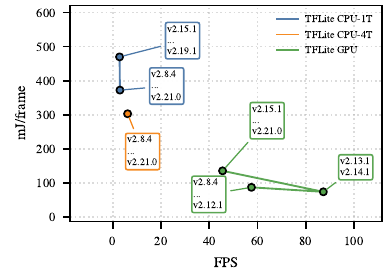}} \\[0.8em]
\multicolumn{3}{@{}c@{}}{\textbf{Pixel 7 Pro}} \\[-0.1em]
\subcaptionbox{MNN.\label{fig:pixel7pro_mnn_versions_tradeoff}}[0.31\textwidth]{%
\includegraphics[width=\linewidth]{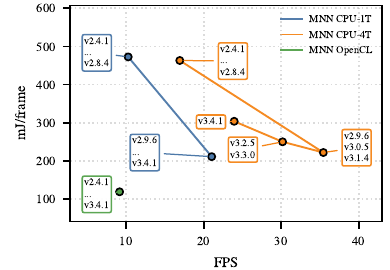}} &
\subcaptionbox{NCNN.\label{fig:pixel7pro_ncnn_versions_tradeoff}}[0.31\textwidth]{%
\includegraphics[width=\linewidth]{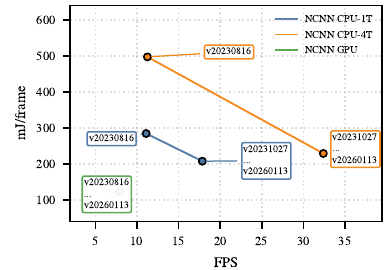}} &
\subcaptionbox{TFLite.\label{fig:pixel7pro_tflite_versions_tradeoff}}[0.31\textwidth]{%
\includegraphics[width=\linewidth]{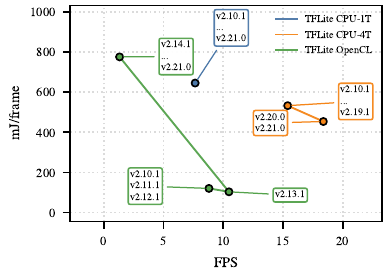}} \\[0.8em]
\multicolumn{3}{@{}c@{}}{\textbf{Orange Pi 5 Plus}} \\[-0.1em]
\subcaptionbox{MNN.\label{fig:orangepi5plus_mnn_versions_tradeoff}}[0.31\textwidth]{%
\includegraphics[width=\linewidth]{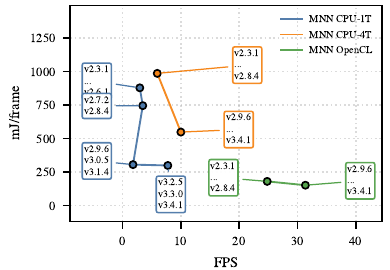}} &
\subcaptionbox{NCNN.\label{fig:orangepi5plus_ncnn_versions_tradeoff}}[0.31\textwidth]{%
\includegraphics[width=\linewidth]{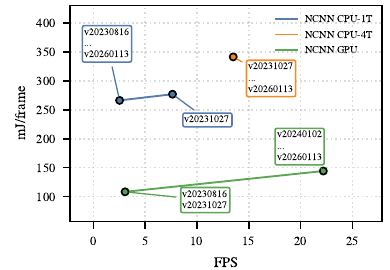}} &
\subcaptionbox{TFLite.\label{fig:orangepi5plus_tflite_versions_tradeoff}}[0.31\textwidth]{%
\includegraphics[width=\linewidth]{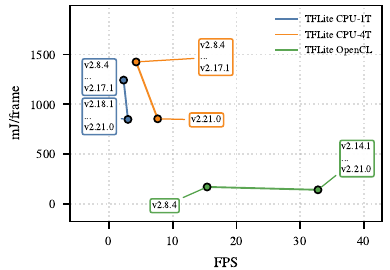}} \\
\end{tabular}
\caption{Complete release-level throughput--energy sweeps for MNN, NCNN, and TFLite on OnePlus 13T, Pixel 7 Pro, and Orange Pi 5 Plus. Rows group devices and columns group frameworks. Within each subplot, markers denote framework releases and colored traces separate CPU-1T, CPU-4T, and accelerator-backed backends; lower-right points indicate higher FPS with lower mJ/frame.}
\label{fig:framework_version_evolution_full}
\end{figure*}

To complement the representative MNN release-evolution case highlighted in Figure~\ref{fig:framework_release_perf_energy}, Figure~\ref{fig:framework_version_evolution_full} collects the complete release-level throughput--energy sweeps for MNN, NCNN, and TFLite on OnePlus 13T, Pixel 7 Pro, and Orange Pi 5 Plus. We keep these full plots in the appendix because the main text focuses on the MNN/OpenCL example with the clearest synchronized kernel/PMC explanation, while the broader multi-framework trajectories serve as supporting evidence for how framework evolution shifts deployment operating points across devices and backends.

Figure~\ref{fig:framework_version_evolution_full} can be interpreted as a $3\times3$ matrix: rows correspond to devices, columns correspond to frameworks, and the colored traces within each panel separate CPU-1T, CPU-4T, and accelerator-backed executions. Each marker is one measured framework release, with the adjacent version label showing where that release lies in the throughput--energy plane. The x-axis reports throughput in FPS and the y-axis reports energy in mJ/frame, so points closer to the lower-right corner represent more desirable operating points.

The complete sweep shows that framework evolution is neither monotonic nor uniform across backends. CPU paths often move within a relatively narrow low-throughput region, whereas OpenCL/Vulkan paths can shift much more sharply because their performance depends on backend maturity, operator coverage, and device-specific kernel implementations. The large lower-right movement of several MNN and TFLite OpenCL points on OnePlus 13T and Orange Pi 5 Plus illustrates this effect, while NCNN's GPU trajectories are comparatively more compact on some devices. These differences are why the main text uses one explainable MNN/OpenCL case for detailed attribution, but the appendix retains the full figure to show that release choice can materially change the final deployment frontier across frameworks and devices.

\section{Alignment and Kernel-Local Estimation Details}
\label{app:alignment_reconstruction_details}

This appendix section groups the design details behind temporal alignment and fine-grained kernel-local counter estimation so that the main paper maintains a concise explanation while preserving reproducibility.

\subsection{Detailed Procedure of \cca{}}
\label{app:cc_align_details}

For completeness, we retain here the fuller step-by-step description of \cca{} that is summarized more compactly in Section~\ref{sec:temporal_alignment_and_data_fusion}. This appendix expands the notation, interpolation process, demeaning/normalization, offset search, and interval-level aggregation logic behind Algorithm~\ref{alg:cc_align}.

In Algorithm~\ref{alg:cc_align}, $X_{raw}$ denotes the reduced PMC anchor trace, where $t^{PMC}_i$ is the timestamp of the $i$-th PMC sample and $s_i$ is the anchor value used for alignment. The original PMC batch is denoted by $C_{raw} = \{(t^{PMC}_i, \mathbf{v}^{PMC}_i)\}$, where $\mathbf{v}^{PMC}_i$ is the full PMC vector recorded at the same timestamp. $Y_{raw}$ denotes the raw power trace, where $t^{rel}_j$ is the monitor-side relative timestamp and $P_j$ is the measured power sample. We use $t^{PMC}_{start}$ and $t^{PMC}_{end}$ to denote the first and last PMC timestamps in $X_{raw}$, respectively. $T_s$ is the native sampling interval of the power monitor. The synchronized power stream after offset recovery is written as $Y_{sync}$.

\begin{figure}[!t]
\centering
\includegraphics[width=0.98\linewidth]{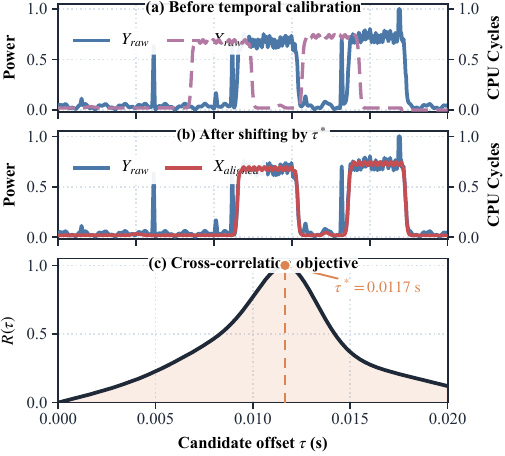}
\caption{Alignment result of \cca{}. Raw power, aligned PMC anchor, and the cross-correlation objective used to estimate $\tau^*$.}
\label{fig:cc_align_demo}
\end{figure}

\begin{figure*}[!t]
\centering
\includegraphics[width=\textwidth]{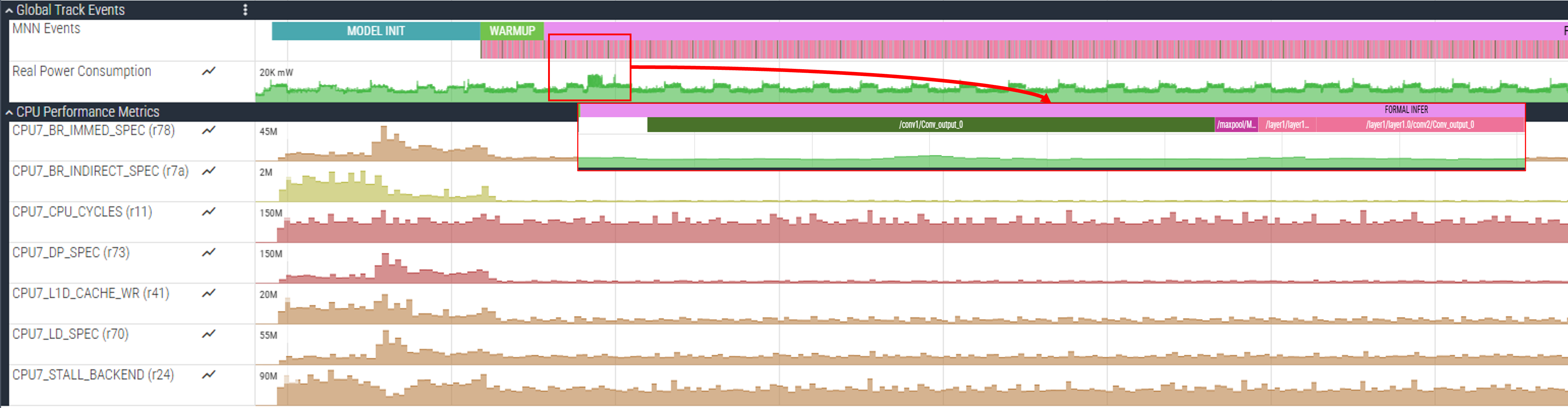}
\caption{Perfetto-based alignment demo for the Orange Pi 5 Plus \texttt{MNN/CPU} deployment. The synchronized trace places whole-device power, representative CPU PMC tracks, and \texttt{MNN} execution events on one shared timeline, exposing how formal inference aligns with both operator-visible execution slices and counter evolution.}
\label{fig:perfetto_cpu_align_demo}
\end{figure*}

Figure~\ref{fig:perfetto_cpu_align_demo} complements Figure~\ref{fig:cc_align_demo} with a concrete aligned Perfetto trace from the Orange Pi 5 Plus \texttt{MNN/CPU} deployment. The trace shows how the synchronized whole-device power stream is placed on the same timeline as CPU PMCs and framework-visible \texttt{MNN} execution records, making it possible to directly relate phase boundaries such as model initialization, warm-up, and formal inference to both power variation and counter activity in one shared view. In the following, we detail the operation of \cca{}.

\paragraph{Step 1: Resample the PMC anchor trace to the power timeline.}
\cca{} first converts the PMC anchor sequence $X_{raw}$ to a relative timeline, $\hat{X}_{raw}=\{(\hat{t}^{PMC}_i,s_i)\}$ with $\hat{t}^{PMC}_i=t^{PMC}_i-t^{PMC}_{start}$, and then resamples it to the power-monitor interval $T_s$, producing $x_{interp}$. We build a uniform grid $t_n=nT_s$, where $n=0,\dots,L_x-1$ and
\begin{equation}
    L_x=\left\lfloor\left(t^{PMC}_{end}-t^{PMC}_{start}\right)/T_s\right\rfloor+1.
\end{equation}
For each $t_n\in[\hat{t}^{PMC}_i,\hat{t}^{PMC}_{i+1})$, we use piecewise-linear interpolation:
\begin{equation}
    x_{interp}[n]=s_i+\left(s_{i+1}-s_i\right)\frac{t_n-\hat{t}^{PMC}_i}{\hat{t}^{PMC}_{i+1}-\hat{t}^{PMC}_i}.
\end{equation}
We do not extrapolate outside the valid overlap range between PMC and power traces. To reduce the influence of additive offsets and scale differences, we then demean and $\ell_2$-normalize the interpolated anchor:
\begin{equation}
    \tilde{x}[n]=\frac{x_{interp}[n]-\bar{x}}{\left\|x_{interp}-\bar{x}\mathbf{1}\right\|_2},
\end{equation}
where $\bar{x}=\frac{1}{L_x}\sum_{n=0}^{L_x-1}x_{interp}[n]$. Only PMC is resampled; the raw power sequence $Y_{raw}$ is kept unchanged so that subsequent power/energy values remain grounded in original measurements.

\paragraph{Step 2: Slide over the raw power stream to recover the optimal temporal offset.}
\cca{} then slides the anchor over $Y_{raw}$ and computes a centered, normalized cross-correlation score for each candidate discrete offset $\tau$ on the power timeline. For the power window at offset $\tau$, we write
\begin{equation}
    y_{\tau}[n]=P[n+\tau], \qquad
    \tilde{y}_{\tau}[n]=\frac{y_{\tau}[n]-\bar{y}_{\tau}}{\left\|y_{\tau}-\bar{y}_{\tau}\mathbf{1}\right\|_2},
\end{equation}
where $\bar{y}_{\tau}=\frac{1}{L_x}\sum_{n=0}^{L_x-1}y_{\tau}[n]$. The correlation objective is then
\begin{equation}
    R(\tau)=\sum_{n=0}^{L_x-1}\tilde{x}[n]\cdot \tilde{y}_{\tau}[n],
\end{equation}
where $L_x$ is the length of $x_{interp}$ and $P[\cdot]$ is the power value in $Y_{raw}$. This demeaning and normalization reduces sensitivity to baseline device power, slowly varying idle offsets, and absolute counter magnitude, so the objective is dominated by shared temporal variation rather than raw level. The optimal offset is
\begin{equation}
    \tau^*=\arg\max_{\tau\in[0,\;L_y-L_x]}R(\tau),
\end{equation}
with $L_y$ the length of $Y_{raw}$. Using $\tau^*$, we calibrate $Y_{raw}$ into synchronized power sequence $Y_{sync}$ on the device \texttt{CLOCK\_MONOTONIC} domain, as illustrated by Figure~\ref{fig:cc_align_demo}.

\paragraph{Step 3: Aggregate synchronized power over PMC intervals.}
After offsetting, \cca{} maps the synchronized power samples in $Y_{sync}$ back to the consecutive PMC intervals induced by $C_{raw}$. For each interval $[t^{PMC}_i, t^{PMC}_{i+1}]$, we accumulate the corresponding power samples to compute interval energy $E_i$, and then derive the average measured power $\bar{P}_i$. The final aligned dataset $\mathcal{D}_{sync}$ is obtained by merging the original PMC batch $C_{raw}$ with these interval-level energy and average-power values. In this way, $E_i$ represents the total energy consumed within the $i$-th PMC interval, while $\bar{P}_i$ is the average measured power in that interval. The recovered offset $\tau^*$ is estimated from the demeaned/normalized anchor and power windows, but the synchronized energy and power values are written back to all PMC counters in $C_{raw}$ using the original synchronized power samples. Interpolation and normalization are therefore used only for offset estimation, not for the final power or energy reporting.

Based on this design, \cca{} bridges both sampling-rate mismatch and asynchronous clocks, producing a synchronized dataset in which external power, PMC samples, and execution records can be jointly analyzed for stage-level energy diagnosis.

\subsection{Estimating Sub-ms Kernel-Local PMC Values}
\label{app:sub_ms_pmc_recovery}

Section~\ref{sec:temporal_alignment_and_data_fusion} states that the raw device-side PMC stream is typically collected below 1~kHz. This refers to the native periodic PMC samples used for whole-trace synchronization. The sub-ms views in Figure~\ref{fig:llamacpp_llm_quant_tradeoff}\subref{fig:llamacpp_qbit_operator_pmc_power_prefill_decode} and Figure~\ref{fig:dvfs_pmc_power} are therefore not obtained by directly reading a single 0.139\,ms, 0.193\,ms, 0.352\,ms, or 0.509\,ms event from one periodic PMC trace. Instead, we estimate the PMC value of repeated executions of the same kernel template, where kernel denotes the smallest traced execution unit exposed by the backend, such as a CPU runtime function, an OpenCL kernel, or a framework-visible execution slice when no lower-level kernel record is available.

\begin{figure*}[!t]
\centering
\subcaptionbox{CPU-backend PMC scaling.\label{fig:repeatability_count_scaling_fit_cpu}}[0.47\textwidth]{%
\includegraphics[width=\linewidth]{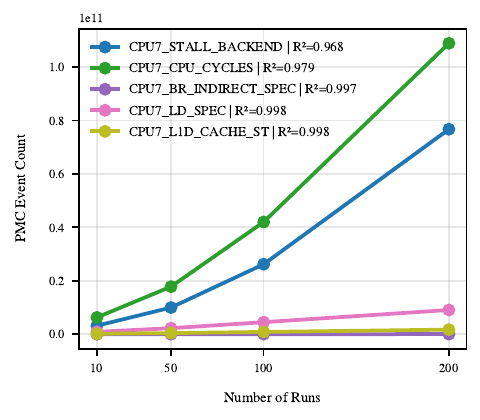}}
\hfill
\subcaptionbox{OpenCL GPU-backend PMC scaling.\label{fig:repeatability_count_scaling_fit_gpu}}[0.47\textwidth]{%
\includegraphics[width=\linewidth]{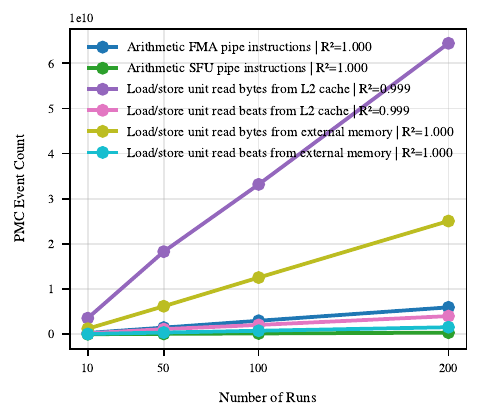}}
\caption{PMC repeatability check on Orange Pi 5 Plus using MNN. Under both CPU and OpenCL GPU execution, accumulated PMC counts across 10, 50, 100, and 200 inference iterations scale almost linearly with the iteration count. The fitted $R^2$ values quantify this linearity, ranging from 0.968 to 0.998 for the selected CPU counters and from 0.999 to 1.000 for the selected GPU counters, supporting the use of repeated aligned runs to fit kernel-local PMC values for fixed workloads.}
\label{fig:repeatability_count_scaling_fit}
\end{figure*}

Before describing this kernel-local fitting procedure, we first validate the repeatability assumption that makes repeated aligned estimation meaningful. We therefore run a fixed MNN workload (ResNet-50 v1.5) on Orange Pi 5 Plus under both CPU and OpenCL GPU backends. For each backend, we keep the model input, runtime configuration, and profiler path unchanged, execute 10, 50, 100, and 200 inference iterations, and accumulate the corresponding CPU-side or GPU-side PMC deltas. Figure~\ref{fig:repeatability_count_scaling_fit} fits each counter against the number of iterations and reports the coefficient of determination $R^2$ to quantify linearity.

The CPU-side counters reach $R^2$ values between 0.968 and 0.998, while the selected GPU-side counters reach $R^2$ values between 0.999 and 1.000. This near-linear scaling shows that, for a fixed deployment and stable runtime configuration, the per-iteration PMC signature is reproducible enough for repeated execution to act as a valid source of additional observations. With that repeatability established, we next estimate each kernel-local PMC value with a scalar ridge least-squares model.

For a fixed deployment and stage, we group repeated instances by kernel template and fit each PMC metric independently. For instance $i$ of a given kernel template, let $d_i=b_i-a_i$ be the traced duration of that smallest execution unit and let $y_i$ be the aligned PMC value assigned to the same interval. We do not couple different kernels or different PMC metrics in one regression. Instead, each pair of kernel template and metric uses one of two one-parameter models.

For duration-proportional counters, we use the \emph{rate} model:
\begin{equation}
    \min_r \sum_{i=1}^{n} (y_i-rd_i)^2 + \lambda r^2,
    \qquad
    \hat{r} = \frac{\sum_i d_i y_i}{\sum_i d_i^2+\lambda},
\end{equation}
with prediction $\hat{y}_i=\hat{r}d_i$. When a single representative value is needed for display, we use $\hat{r}\bar{d}$, where $\bar{d}$ is the mean duration of the grouped kernel instances.

For duration-insensitive aggregate counters, we use the \emph{total} model:
\begin{equation}
    \min_c \sum_{i=1}^{n} (y_i-c)^2 + \lambda c^2,
    \qquad
    \hat{c} = \frac{\sum_i y_i}{n+\lambda},
\end{equation}
with prediction $\hat{y}_i=\hat{c}$. Unless explicitly stated otherwise, the fitted scalar is clipped to zero when the unconstrained estimate is negative. This non-negativity constraint prevents noise in the aligned samples from producing physically implausible negative PMC values.

To summarize fitting accuracy, we report the mean-normalized RMSE (\%) (denoted in our analysis scripts as \texttt{rel\_rmse\_pct\_mean}), defined as
\begin{equation}
    \mathrm{RelRMSE}_{\mathrm{mean}}(\%)
    =
    100 \times \frac{\mathrm{RMSE}}{|\bar{y}|},
\end{equation}
where $y$ is the loop-level ground-truth value of a metric, aggregated once per loop, and $\bar{y}$ is its mean. This metric therefore measures fitting error as a percentage of the average observed level of that metric. On Orange Pi 5 Plus, the 4-core llama.cpp quantization-comparison CPU workload yields 10.928\% mean and 15.806\% p90, with per-core means ranging from 10.158\% to 11.495\% and per-core p90 values ranging from 14.813\% to 16.539\%; the 6-run MNN/OpenCL multi-version GPU workload yields 6.590\% mean and 8.128\% p90, while the per-run mean spans 6.257\%--6.897\% and the per-run p90 spans 7.322\%--10.334\%. On OnePlus 13T GPU, averaging the ResNet-50 v1.5 and MobileViT-S MNN/OpenCL floating-point workloads, the overall fit error is 5.0454\% mean and 8.1627\% p90.

The displayed blue PMC traces in Figures~\ref{fig:llamacpp_llm_quant_tradeoff}\subref{fig:llamacpp_qbit_operator_pmc_power_prefill_decode} and~\ref{fig:dvfs_pmc_power} should therefore be interpreted as fitted kernel-local PMC values placed on repeated instances of the same smallest execution unit, not as a multi-bin deconvolution of one below-1~kHz periodic PMC stream. By contrast, the orange power curves are direct slices from the synchronized 100~kHz power stream $Y_{sync}$ and therefore retain true sub-ms temporal resolution without reconstruction.

\section{Kernel-Level OpenCL Case Study}
\label{app:kernel_level_case_study}

This appendix section isolates the representative OpenCL kernel path used in the main-text diagnosis and collects the synchronized-trace and source-level evidence in one place.

\subsection{Standalone Analysis of \texttt{conv\_2d\_1x1\_c8h1w4}}
\label{app:mnn_opencl_c8h1w4}

\begin{figure*}[!t]
\centering
\includegraphics[width=\textwidth]{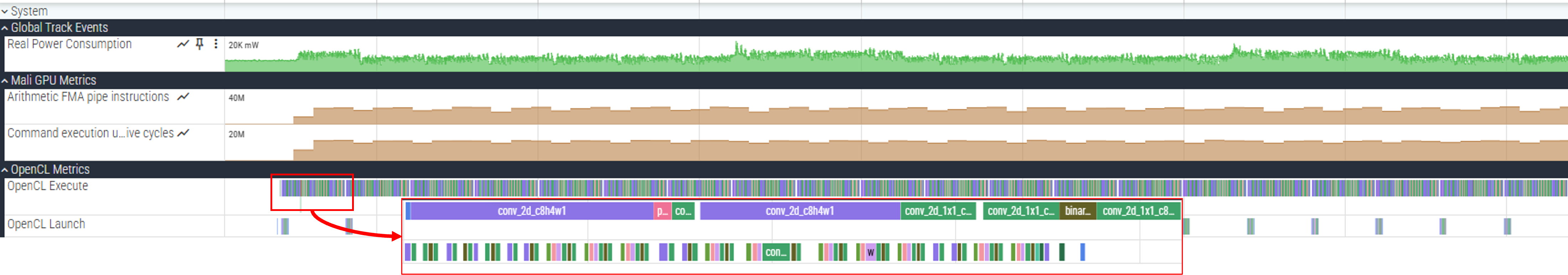}
\caption{Perfetto-based synchronized tracing of the \texttt{ResNet-50 v1.5} \texttt{MNN/OpenCL} deployment on Orange Pi 5 Plus. The trace simultaneously shows aligned whole-device power, Mali GPU PMC tracks, and OpenCL execution records, including operator-visible OpenCL launch/execute intervals such as \texttt{conv\_2d\_c8h4w1} and \texttt{conv\_2d\_1x1\_c8h1w4}.}
\label{fig:perfetto_opencl_demo}
\end{figure*}

Figure~\ref{fig:perfetto_opencl_demo} provides the broader synchronized Perfetto context for the same \texttt{ResNet-50 v1.5} \texttt{MNN/OpenCL} deployment on Orange Pi 5 Plus, showing how whole-device power, GPU PMCs, and OpenCL operator execution are aligned on one shared timeline. Building on that full-trace view, this subsection zooms in on the representative \texttt{conv\_2d\_1x1\_c8h1w4} path that accounts for a large share of the observed MNN OpenCL improvement.

\begin{figure*}[!t]
\centering
\includegraphics[width=\textwidth]{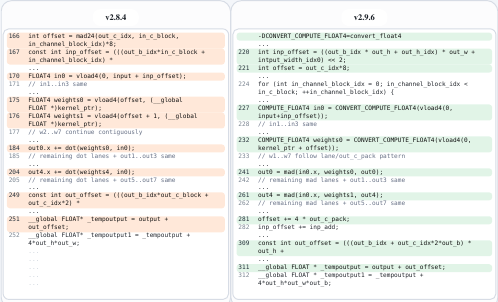}
\caption{Isolated comparison of \texttt{conv\_2d\_1x1\_c8h1w4} in MNN v2.8.4 and v2.9.6.}
\label{fig:mnn_opencl_c8h1w4_only_compare}
\end{figure*}

\textbf{Conclusion.}
If we isolate only the 1$\times$1 kernel path, the largest single contributor to the OpenCL improvement is the rewrite of the kernel \texttt{conv\_2d\_1x1\_c8h1w4} itself. In the trace, its total runtime drops from 1104.529\,ms to 770.443\,ms, a reduction of about 334.1\,ms. The newer version is invoked slightly more often, yet its mean per-invocation runtime still falls from 0.502\,ms to 0.335\,ms, corresponding to an improvement of about 33\%. More importantly, the main reason is not the macro \texttt{CONVERT\_COMPUTE\_FLOAT4}, nor an obvious reduction in memory waiting. Instead, the dominant change is that the kernel core moves from a \texttt{dot}-based horizontal-reduction style to a \texttt{mad}-based vector-accumulation style that better matches the FMA/vector execution pattern of Mali GPUs.

\textbf{Most important source-level differences.}
First, the kernel changes from scalar-style \texttt{dot} reduction to vector-style \texttt{mad} accumulation. In the older version, each output scalar is updated by statements of the form \texttt{out0.x += dot(weights0, in0)}, whereas the newer version uses statements such as \texttt{out0 = mad(in0.x, weights0, out0)}. Conceptually, the former performs four multiply-add operations followed by a horizontal reduction to produce one scalar, while the latter broadcasts one scalar input component and directly updates a \texttt{COMPUTE\_FLOAT4} output vector. For the GPU, the latter is a much more natural mapping because it avoids repeated horizontal reductions.

Second, the weight layout is rewritten to serve the new \texttt{mad}-oriented micro-kernel. Rather than simply loading consecutive weights as in the older implementation, the newer version introduces an \texttt{out\_c\_pack}-based access pattern that spaces weight loads by pack stride. This indicates that the optimization is not just a mechanical replacement of \texttt{dot} with \texttt{mad}; the surrounding weight organization is also redesigned to better support vector FMA execution.

Third, address computation inside the loop is simplified substantially. The older implementation repeatedly recomputes offsets with nested index formulas in each iteration, whereas the newer implementation hoists the base addresses and then advances them using regular increments such as \texttt{offset += 4 * out\_c\_pack} and \texttt{inp\_offset += inp\_add}. This reduces integer address overhead and makes the access stride more regular.

Fourth, the input/output buffer packing order also appears to change in a way that better serves the new micro-kernel. This change is unlikely to be the single decisive source of speedup by itself, but it helps make the loop structure more linear and easier for the GPU to sustain at high utilization.

\textbf{Why the newer version is much faster.}
The Mali counters make the main cause quite clear. \texttt{Arithmetic FMA pipe instructions} decrease from 18.60\,M to 11.23\,M, a reduction of about 39.6\%, and \texttt{Average cycles per non-fragment thread} decrease from 77.44 to 42.33, a reduction of about 45.3\%. By contrast, \texttt{Command stream 0 wait stall cycles} decrease by only about 2.2\%, while \texttt{Output external read bytes} even increase. This pattern shows that the major gain comes from cheaper computation rather than from a dramatic reduction in memory waiting. The older \texttt{dot}-based kernel behaves more like repeated scalar reductions, whereas the newer \texttt{mad}-based kernel feeds the GPU with a form that is better aligned with Mali's vector FMA pipeline.

\textbf{Takeaway.}
The dominant reason why MNN v2.9.6 is faster is that \texttt{conv\_2d\_1x1\_c8h1w4} is rewritten from a \texttt{dot}-reduction kernel into a \texttt{mad}-based vector-FMA micro-kernel, together with coordinated changes to weight layout, input/output packing, and address stepping. The largest share of the gain therefore comes from the kernel rewrite itself; \texttt{CONVERT\_COMPUTE\_FLOAT4} acts mainly as a surrounding type-abstraction mechanism rather than the root cause of the speedup.

\end{document}